\documentclass[twocolumn,numberedappendix, twocolappendix,appendixfloats]{openjournal}

\usepackage[english,english]{babel}
\usepackage{amsmath}
\usepackage{soul}
\usepackage{graphicx}
\usepackage{float}
\usepackage{bm}
\usepackage{comment}
\usepackage{xcolor}
\usepackage{enumitem}
\usepackage{physics}
\usepackage{xspace}
\usepackage{longtable}
\usepackage{fontawesome5}

\usepackage{lineno}

\usepackage{orcidlink}
\usepackage{amsmath}  
\usepackage{natbib}

\definecolor{linkcolor}{rgb}{0.0,0.3,0.5}

\usepackage{hyperref}
\hypersetup{
    unicode,
    colorlinks=true,
    linkcolor=linkcolor,
    citecolor=linkcolor,
    filecolor=linkcolor,
    urlcolor=linkcolor,
}

\newcommand{\gaia}{\textit{Gaia}\xspace}
\newcommand{\sfive}{${S}^5$\xspace}
\newcommand{\unit}[1]{\ensuremath{\mathrm{\,#1}}\xspace}
\newcommand{\feh}{\unit{[Fe/H]}}
\newcommand{\kms}{\unit{km\,s^{-1}}}
\newcommand{\masyr}{\unit{mas\,yr^{-1}}}
\newcommand{\muone}{\ensuremath{\mu_{\phi,1}}\xspace}
\newcommand{\mutwo}{\ensuremath{\mu_{\phi,2}}\xspace}
\newcommand{\Msun}{\unit{M_\odot}}

\DeclareMathOperator{\atantwo}{atan2}

\defcitealias{Koposov+2023}{K23}
\defcitealias{Vasiliev+2021}{VBE21}

\makeatletter
\def\frontmatter@title@below{}
\def\frontmatter@above@affilgroup{\vspace*{0.15in}}
\makeatother

\begin{document}

\title{A kink in the Orphan--Chenab stream constrains the past orbit of the LMC}

\shorttitle{A kink in the OC stream}
\shortauthors{Erkal et al. (\sfive Collaboration)}

\makeatletter
\def\frontmatter@collaboration@above{\centering}
\makeatother
\altaffiltext{$\dagger$}{Corresponding author: \texttt{d.erkal@surrey.ac.uk}. Author affiliations are listed at the end of this paper.}

\author{Denis~Erkal~\orcidlink{0000-0002-8448-5505}$^{\dagger,1}$}
\noaffiliation
\author{Sergey~E.~Koposov~\orcidlink{0000-0003-2644-135X}$^{2,3}$}
\noaffiliation
\author{Ting~S.~Li~\orcidlink{0000-0002-9110-6163}$^{4,5,6}$}
\noaffiliation
\author{Oliver~Newton~\orcidlink{0000-0002-2769-9507}$^{1}$}
\noaffiliation
\author{Lara~R.~Cullinane~\orcidlink{0000-0001-8536-0547}$^{7}$}
\noaffiliation
\author{Gary~S.~Da~Costa~\orcidlink{0000-0001-7019-649X}$^{8}$}
\noaffiliation
\author{Alexander~P.~Ji~\orcidlink{0000-0002-4863-8842}$^{9,10,11}$}
\noaffiliation
\author{Kyler~Kuehn~\orcidlink{0000-0003-0120-0808}$^{12}$}
\noaffiliation
\author{Geraint~F.~Lewis~\orcidlink{0000-0003-3081-9319}$^{13}$}
\noaffiliation
\author{Guilherme~Limberg~\orcidlink{0000-0002-9269-8287}$^{9,10}$}
\noaffiliation
\author{Sarah~L.~Martell~\orcidlink{0000-0002-3430-4163}$^{14}$}
\noaffiliation
\author{Madeleine~McKenzie~\orcidlink{0000-0002-1715-1257}$^{15}$}
\noaffiliation
\author{Aldo~Mura-Guzm{\'a}n~\orcidlink{0000-0003-1711-1981}$^{16,17}$}
\noaffiliation
\author{Andrew~B.~Pace~\orcidlink{0000-0002-6021-8760}$^{18}$}
\noaffiliation
\author{Nora~Shipp~\orcidlink{0000-0003-2497-091X}$^{19}$}
\noaffiliation
\author{Sam~A.~Usman~\orcidlink{0000-0003-0918-7185}$^{20}$}
\noaffiliation
\author{Yong~Yang~\orcidlink{0000-0001-7609-1947}$^{21}$}
\noaffiliation
\author{Daniel~B.~Zucker~\orcidlink{0000-0003-1124-8477}$^{16,17}$}
\noaffiliation
\author{Nathaniel~Starkman~\orcidlink{0000-0003-3954-3291}$^{22}$}
\noaffiliation
\collaboration{The \sfive\ Collaboration}

\begin{abstract}
The Orphan-Chenab (OC) stream is a poster child for the effect of the Large Magellanic Cloud (LMC) on structures in the Milky Way. In this work, we report the discovery of a previously predicted kink in the OC stream at the location of the closest passage of the LMC $\sim240$ Myr ago at a distance of $\sim15$ kpc. We fit the stream with a triaxial Milky Way and LMC potential, and we reproduce the positions and kinematics of the $\sim 210^\circ$ extent of the stream. We explore how the kink is formed and find that it is due to a precise flyby of the LMC as the stream is approaching apocenter. We find that the Milky Way halo must be substantially flattened and triaxial ($c/a \sim 0.38$, $b/a \sim 0.83$) with symmetry axes significantly misaligned with the Milky Way disk ($\sim45^\circ$ from normal to the disk). Interestingly, the long axis of our halo is close to the long axis needed to maintain the Gaia-Sausage-Enceladus debris. However, the orientation of this dark halo differs significantly from the orientation inferred from previous fits to the Sagittarius stream. This suggests that the streams may be experiencing a different effective potential due to the mutual deformation of the Milky Way and the LMC. We infer a Milky Way mass of $4.72^{+0.13}_{-0.12}\times10^{11} {\rm M}_\odot$ within 50 kpc, and a total LMC mass of $(1.64\pm0.28)\times10^{11} {\rm M}_\odot$, comparable to recent measurements. As forming the kink feature requires a precise flyby of the LMC, it enables a more precise localization of the LMC’s past orbit, and we use this feature to measure how much dynamical friction the LMC has experienced. We find that the LMC requires $3.1^{+0.9}_{-0.7}$ times as much dynamical friction as expected from the Chandrasekhar dynamical friction formalism.
\end{abstract}

 
\maketitle

\section{Introduction}
\label{sec:intro}
\setcounter{footnote}{0}

Over the past 15 years, it has become clear that the Large Magellanic Cloud (LMC) has a substantial effect on our Galaxy. One of the first observational hints of this came from \cite{Kallivayalil+2013}, who showed the LMC needed a mass $>10^{11}\Msun$ in order for the Small Magellanic Cloud (SMC) to have been bound to it in the past. With this large of a mass, \cite{Gomez+2015} predicted that the Milky Way should move in response to the LMC and that this could have an effect on stellar streams. \cite{Penarrubia+2016} accounted for this reflex motion when studying the kinematics of Local Group galaxies and the timing argument, and inferred an LMC mass of $2.5\times10^{11}\Msun$. Furthermore, \cite{Erkal+2018} predicted that the LMC should misalign the proper motion of the Tucana III stellar stream. However, it was the data from \gaia DR2 \citep{GaiaDR2} that revolutionized our understanding of the LMC's effect on the Milky Way. 

First, \cite{Koposov_etal_2019} showed that the Orphan \citep{Grillmair_2006,Belokurov_etal_2007} and Chenab \citep{Shipp_etal_2018} streams are actually the same stream, with proper motions significantly misaligned with the stream track in the Southern hemisphere. \cite{Erkal+2019} modelled the OC stream and found the LMC could naturally explain this misalignment and inferred an LMC mass of $1.38\times10^{11}\Msun$. \cite{Shipp+2019} found that many of the southern streams exhibit a similar misalignment and \cite{Shipp_etal_2021} demonstrated that all of these misalignments could be naturally explained by the LMC with a mass of $(1.4-1.9)\times10^{11}\Msun$. \cite{Vasiliev+2021} fit the Sagittarius stream \citep[e.g.][]{Ibata+2001,Majewski+2003} and inferred an LMC mass of $1.3\times10^{11}\Msun$. Furthermore, \cite{Erkal+2021} and \cite{Petersen+2021} detected the reflex motion of the Milky Way due to the LMC, and \cite{Belokurov+2019} and \cite{Conroy+2021} detected the distortions of the Milky Way stellar halo, both of which had been previously predicted \citep[e.g.][]{Garavito-Camargo+2019}.

The LMC's substantial effect on our Galaxy has made it more challenging to infer the shape of our Galaxy's dark matter halo. Cosmological simulations predict that the Milky Way halo should be oblate, once baryons are accounted for, with a short axis which is aligned with the normal of the Milky Way disk \citep[e.g.][]{Chua+2019,Prada+2019}. 
To measure our Galaxy's shape, \cite{Law+2010} used the Sagittarius stream and inferred a triaxial dark matter halo which was significantly misaligned with the Milky Way disk. However, \cite{Vera-Ciro+2013} demonstrated that the LMC has a substantial effect on this stream and showed that a rounder halo would be inferred if the LMC's effect was included. \cite{Vasiliev+2021} fit the Sagittarius stream, including the LMC's effect, using a twisted, triaxial Milky Way halo which was misaligned with the disk in the outskirts. \cite{Erkal+2019} and \cite{Koposov+2023} modelled the OC stream using a different set of oblate and prolate halos and found that a different orientation of the halo was required. However, we note that since \cite{Erkal+2019} and \cite{Koposov+2023} used a different form of the potential to that of \cite{Vasiliev+2021}, their results cannot directly be compared. If these disagreements are real, they could be due to the fact that the LMC and the Milky Way deform each other's dark matter haloes \citep[][]{Garavito-Camargo+2019}. Indeed, \cite{Lilleengen_etal_2023} and \cite{Brooks+2024,Brooks+2025} showed that these distortions could have a significant effect on stellar streams. 

Robustly measuring our Galaxy's dark matter halo is especially relevant since other tracers also prefer a dark matter halo which is misaligned with the disk. \cite{Han+2023} argued that a tilted dark matter halo could explain the observed disk warp and flare. Similarly, the debris from Gaia-Sausage-Enceladus \citep[GSE,][]{Belokurov+2018,Haywood+2018,Helmi+2018} requires a dark matter halo which is misaligned with the disk to keep it stable \citep[][]{Han+2022,Dillamore&Sanders_2026}. Cosmological simulations of Milky Way-like haloes suggest that such tilts are common in systems with an LMC analogue satellite companion \citep{Shao+2021}. Finding a consistent potential in the Milky Way that can match all of these observations would allow us to better understand our Galaxy's history.

Another open question about the LMC is whether it is on its first or second approach to the Milky Way \citep{Besla+2007,Vasiliev_2024}. This depends on both the masses of the Milky Way and LMC and on how much dynamical friction the LMC experiences during its infall. Many previous works on the LMC used the Chandrasekhar local formulation of dynamical friction \citep{Chandrasekhar_1943}, however \cite{Weinberg_1989} showed that the distortions of the host halo substantially change how the satellite's orbit decays. The strength of this dynamical friction also changes in alternative dark matter models \citep[e.g.][]{Lancaster+2020,Slone_etal_2023,Glennon_etal_2023}, thus providing another window into the dark sector. Stellar streams provide an avenue to constrain this dynamical friction since some of the streams pass close to the LMC in the past \citep[][]{Erkal+2019,Shipp_etal_2021,Cohen+2026}. We note that hypervelocity stars ejected by the LMC provide a complementary tracer to study its past orbit \citep{Han_etal_2025}.

In this paper, we address both the Milky Way's dark matter halo and the strength of the LMC's dynamical friction with the Orphan--Chenab (OC) stream. This stream has one of the closest and slowest passages relative to the LMC and thus receives the largest perturbation from the LMC \citep{Shipp_etal_2021,Cohen+2026}. This passage is also the oldest, taking place $\sim 300$ Myr ago \citep[][]{Erkal+2019,Koposov+2023,Shipp_etal_2021}, thus providing the longest lever arm on the LMC's orbit. Interestingly, a number of previous papers have predicted a sharp, kink-like feature in the stream due to the passage of the LMC \citep[e.g.][]{Erkal+2019,Shipp_etal_2021,Koposov+2023,Warren+2025}. Identifying and characterizing this feature would enable us to gain a deeper understanding of the precise trajectory of the LMC over its recent past. In order to better compare with previous results, we use the same twisted, triaxial Milky Way halo as \cite{Vasiliev+2021}. This allows us to directly compare the inferred Milky Way halo shape and thus determine if streams in the Milky Way experience a consistent gravitational potential.

This paper is organized as follows. In Section~\ref{sec:obs}, we present the discovery of the kink feature in the OC stream. In Section~\ref{sec:modelling}, we present our modelling setup and explain how we compute and explore the likelihood of our models. In Section~\ref{sec:fits}, we present the results of our fits: we explain how the kink feature forms and show the inferred strength of dynamical friction, mass and shape of the Milky Way halo, and mass of the LMC. We discuss the implications of these results in Section~\ref{sec:disc}. Finally, we conclude in Section~\ref{sec:conclusions}.

\section{Observations}
\label{sec:obs}
\subsection{Motivation}


\begin{figure*}%
\centering
\includegraphics{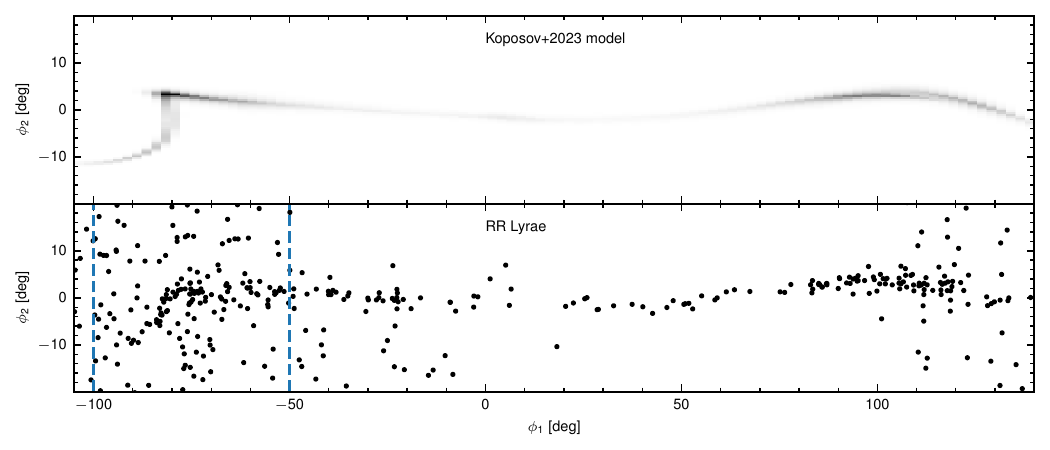}
\caption{Observational detection of the kink in the OC stream with RR Lyrae. The top panel shows the best-fit model of the OC stream fitted to the data $\phi_1>-80^\circ$ from \citetalias{Koposov+2023}, which did not include a kink. The bottom panel shows the RR Lyrae from {\it Gaia} DR3 with proper motions and distances matching the extrapolation of \citetalias{Koposov+2023} predictions (see Eq.~\ref{eq:rrl_sel}). There is a clear kink in the RR Lyrae at $\phi_1 \sim -80^\circ$. The vertical dashed-blue lines show the range of $\phi_1$ shown in Figures \ref{fig:oc_obs_delve} and  \ref{fig:oc_obs_s5}.}\label{fig:oc_obs_rrl}
\end{figure*}

\begin{figure*}%
\centering
\includegraphics{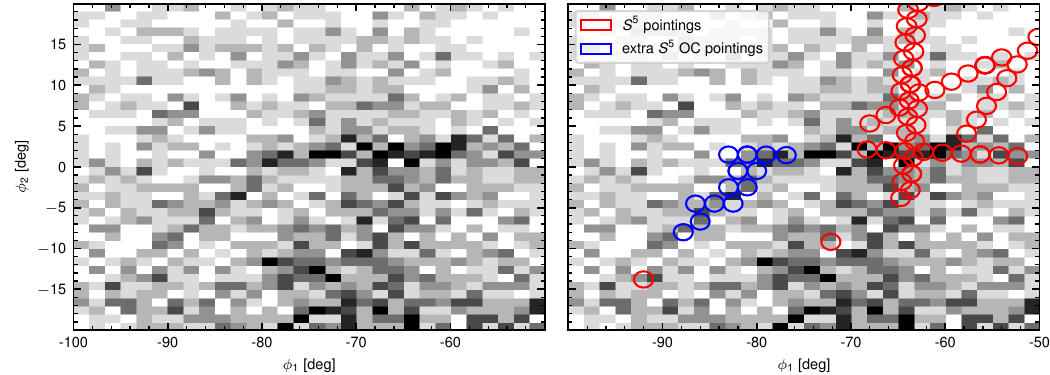}
\caption{Observational detection of the kink in the OC stream with DELVE DR3 RGB stars. The left panel shows the 2D histogram of DELVE RGB stars with proper motion selection analogous to RRL selection, and with RGB photometric selection in colour-absolute magnitude space using the distance spline from \citetalias{Koposov+2023}. The observed turnover of the stream track matches that of the RR Lyrae. The right panel shows the same DELVE map with \sfive pointings overplotted. The dedicated OC stream kink pointings observed in 2021-2022 are highlighted in blue, while other regular \sfive pointings are shown in red.}\label{fig:oc_obs_delve}
\end{figure*}

Following the analysis presented in the works of \citet{Erkal+2019} and \citet{Koposov+2023} (referred to as \citetalias{Koposov+2023} throughout the rest of the paper), it became clear that the best-fit model of the perturbation of the OC stream has a sharp feature associated with a closest encounter with the LMC: see Figure 4 of \citet{Erkal+2019}, and Figure 24 of \citetalias{Koposov+2023}. We reproduce the model on the top panel of Figure~\ref{fig:oc_obs_rrl}, showing the density on the sky of the stream stars expected from the best-fit model. The closest approach of the LMC in that model leads to a sharp feature (i.e., a kink) at $\phi_1\sim -80^\circ$. As in these previously mentioned works on the OC stream, we use the same stream coordinates as \cite{Koposov_etal_2019}.

We first looked at detecting this feature using RR Lyrae in \gaia DR2 while working on \citetalias{Koposov+2023}. 
Here we present the analysis based on \gaia DR3.
To select stars outside the $\phi_1>-75^\circ$ region probed in \citetalias{Koposov+2023}, we take the proper motion splines derived in \citetalias{Koposov+2023} (their Table B5) and adjust slightly the spline knots in the $-90^\circ<\phi_1<-80^\circ$ range. We also adjust the stream track and radial velocity knots in the $-90^\circ<\phi_1<-70^\circ$ range.  For the distance modulus we use the spline knots of \citetalias{Koposov+2023} (their Table B1), adjusted slightly at both ends of the stream.
The updated knots are provided in the data release accompanying the paper (file {\tt oc\_kink\_spline\_knots.fits}). 
The spline functions for proper motions ${\mathcal M}_1(\phi_1)$, ${\mathcal M}_2(\phi_1)$ and distance modulus ${\mathcal D}(\phi_1)$ are defined as cubic smoothing splines with smoothing condition s=0.02 for proper motion and s=0.05 for distance modulus (we use the {\tt scipy.interpolate.UnivariateSpline}).
We select the RRL stars with the following conditions applied to  the \citet{Clementini2023} catalogue:
\begin{equation}
\label{eq:rrl_sel}
\begin{aligned}
\sqrt{(\mu_{\phi,1}-{\mathcal M}_1(\phi_1))^2+(\mu_{\phi,2}-{\mathcal M}_2(\phi_1))^2}&<0.7\masyr\\
|(m-M)-{\mathcal D}(\phi_1)|&<0.5 \,.
\end{aligned}
\end{equation}

\begin{figure*}%
\centering
\includegraphics{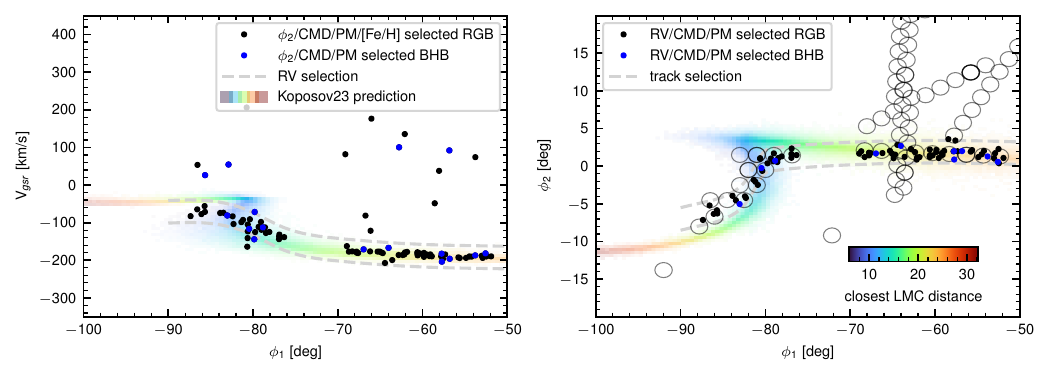}
\caption{Observational detection of the kink in the OC stream with \sfive spectroscopy. The left panel shows the radial velocity of stars vs $\phi_1$ corrected for the Solar reflex motion. The best-fit model from \citetalias{Koposov+2023}, coloured by closest approach distance to the LMC, is shown as the figure background in both panels. Dots of different colours show the stars that were selected using proper motions, colour-magnitude and that lie within 1.5 degrees of the stream track. The black dots show metal-poor RGB stars, the blue dots show BHB stars (more details are given in the text). 
The right panel shows the sky distribution of stars. As background, we show again the best-fit model from \citetalias{Koposov+2023}. The circles show the \sfive fields and the points show the stars with the same selection as the stars in the left panel but without spatial selection and instead with the radial velocity selection (i.e.\ requiring the stars to be within the dashed lines on the left panel). The dashed lines plotted on the right panel show the spatial selection that was used to select stars shown as black points on the left.}\label{fig:oc_obs_s5}
\end{figure*}

The bottom panel of Figure~\ref{fig:oc_obs_rrl} shows the resulting distribution of RR Lyrae.  We release this catalogue of stars with the paper (file {\tt oc\_kink\_rrl.fits}). The stars clearly show a kink in the stream similar to the one predicted by the model, although different in detail. A similar, although less clear, picture was seen when we applied this to the {\it Gaia} DR2 RRL catalogue \citep{Clementini2019}, while preparing \citetalias{Koposov+2023}. To further support the possible detection of the stream kink, we also looked at the DECam Local Volume Exploration (DELVE) survey \citep{DrlicaWagner2022} data.
The left panel of Figure~\ref{fig:oc_obs_delve} shows the density of stars selected using the DELVE DR3 release cross-matched to \gaia DR3 \citep{GaiaDR3}. We apply a proper motion selection similar to the RR Lyrae one and assume the same distance modulus behaviour vs. $\phi_1$. We also adopt a red giant branch (RGB) selection mask in colour-absolute magnitude space similar to the one adopted in \citetalias{Koposov+2023} (their Figure 3). The catalogue of selected stars is released with the paper (file {\tt oc\_kink\_delve\_rgb.fits}). The RGB stars show exactly the same feature as the RR Lyrae stars with a sharp kink in the stream track at $\phi_1=-80^\circ$.

\subsection{\sfive observations}

The \sfive survey \citep[Southern Stellar Stream Spectroscopic Survey,][]{Li_etal_2019} was originally developed to study the stellar streams discovered in the Dark Energy Survey \citep[][]{Shipp_etal_2018}, but has also been used for spectroscopic follow-up of dwarf galaxies, globular clusters, and their tidal debris. Motivated by the discovery of the structure predicted by the model using RR Lyrae and in order to confirm its association with the Orphan stream, we placed 13 additional \sfive fields in the $-90^\circ<\phi_1<-80^\circ$ and $-15^\circ<\phi_2<5^\circ$ area.
These fields were observed between 2021 and 2022. The right panel of Figure~\ref{fig:oc_obs_delve} shows all the \sfive fields and the extra added fields. The targets in these fields were selected with a typical \sfive stream strategy using \gaia photometry and astrometry \citep[see][]{Li_etal_2019}. The selection was done using the predictions of distance and proper motion from the \citetalias{Koposov+2023} model.

The data were analysed together with other \sfive data and were released as internal data release DR3.7 in 2024. We use these data for the paper. These data are the basis of the public \sfive DR2 (Li, Koposov+ in prep). We only use the measurements of stars with the {\tt good\_star} quality flag set \citep[see][]{Li_etal_2019} and with a signal-to-noise ratio above 3 in either the blue or the red arm of the spectrograph. We release the catalogue of stars that was used for this paper to help reproducibility (file {\tt oc\_kink\_s5\_members.fits}).

Figure~\ref{fig:oc_obs_s5} shows the analysis of the \sfive measurements in the region of interest, $-90^\circ<\phi_1<-50^\circ$.
Here we use the RGB sample defined earlier, and a sample of blue horizontal-branch (BHB) stars selected in the space of colour and absolute magnitudes.
The left panel shows the radial velocity of stars vs. angle along the stream, while the right panel shows the spatial distribution of stars.
All of the stars in these panels were selected to have proper motions $\mu_{\phi,1}, \mu_{\phi,2}$ within 0.4 mas yr$^{-1}$ of the ${\mathcal M}_1(\phi_1)$,${\mathcal M}_2(\phi_1)$ splines, and have been selected using colours and absolute magnitudes. Black points are the metal-poor RGB stars with the \sfive measurement of $\feh<-1.5+ \sigma_{\feh}$ (here $\sigma_{\feh}$ is the uncertainty of spectroscopic metallicity). Blue points are the BHB stars; no metallicity selection is applied to them.
The points on the left panel are selected to lie within 1.5 degrees of the approximate stream track (indicated by dashed lines on the right panel). The points on the right panel are selected to lie within 30 \kms of the stream radial velocity track (indicated by dashed lines on the left panel). The figure follows the approach of Figure~1 from \citetalias{Koposov+2023} where the black points on each panel are selections from other panels, i.e.\ stars on the left panel are not selected by radial velocity (RV), while black points on the right panel are not selected by sky position.

For the rest of the paper, we use the sample identified in this section to further constrain the LMC orbit. Specifically, we use the 41 stars at $\phi_1<-70^\circ$ that were selected using the colour-magnitude diagram (CMD), proper motion and (for the RGB stars) [Fe/H]. We do not apply the radial velocity and stream track selections shown in Figure~\ref{fig:oc_obs_s5} to this sample (see Section~\ref{sec:modelling} for more details).

\section{Dynamical Modelling Setup}
\label{sec:modelling}

\subsection{Modelling setup}
\label{sec:modelling_setup}

In order to model the OC stream, we take a broadly similar approach to \citetalias{Koposov+2023} with a few key differences. First, in this work we use the Milky Way potential from \cite{Vasiliev+2021} (hereafter referred to as \citetalias{Vasiliev+2021}). This consists of a bulge and an exponential disk whose parameters are fixed, and a twisted dark matter halo. We make this choice so that we can directly compare the inferred Milky Way potential parameters between the OC stream and the Sagittarius stream. 

Second, we use the particle spray approach of \cite{Chen+2025a} implemented in \textsc{agama} \citep{vasiliev_agama} with two modifications. Since we want to match the observables of a fully disrupted stream, we have the progenitor mass evolve from its initial mass at the beginning of the simulation to zero at the present day. We also allow for time-dependent potentials, which are crucial for including the effect of the LMC. As in \cite{Chen+2025a}, the progenitor is modelled as a Plummer sphere, and we find that an initial progenitor mass of $2\times10^{7}\Msun$ and a scale radius of $0.5$ kpc is able to reproduce the observed width of the OC stream. For the fiducial fits in our simulation, we use $40,000$ particles for each stream. We fix the random seed in these runs to avoid extra scatter in our likelihood.

For completeness, we now describe the Milky Way potential from \citetalias{Vasiliev+2021}. For the bulge, we use a spherical density profile
\begin{equation}
\rho_{\rm bulge} \propto \Big(1 + \frac{r}{r_{s,b}}\Big)^{-\gamma_b} \exp\Big( - \frac{r^2}{r^2_{\rm t,b}} \Big)
\end{equation}
where the scale radius $r_{s,b}=0.2$ kpc, the truncation radius $r_{t,b}=1.8$ kpc, and $\gamma_b=1.8$. The overall density is fixed by requiring the total mass to be $1.2\times10^{10}\Msun$. The disk has an exponential, isothermal profile
\begin{equation}
\rho_{\rm disk} \propto \exp\Big( -\frac{R}{R_d} \Big) {\rm sech}^2 \Big( \frac{z}{2h_d}\Big)
\end{equation}
where $R$ is the cylindrical radius, $z$ is the height above the disk, $R_d=3$ kpc is the disk scale radius, and $h_d=0.4$ kpc is the disk scale height. The overall density is fixed by requiring the total mass to be $5\times10^{10} \Msun$. As noted in \citetalias{Vasiliev+2021}, these values were chosen so that the stellar distribution is close to the values suggested by \cite{McMillan_2017}. 

For the dark matter halo, we use a flexible with
\begin{equation}
\rho_{\rm halo} \propto \Big(\frac{s}{r_{s, h}} \Big)^{-\gamma} \Big(1+\frac{s^\alpha}{r_{s,h}^\alpha}\Big)^{(\gamma-\beta)/\alpha} \exp\Big( -\frac{s^2}{r_{t,h}^2}\Big)
\end{equation}
where
\begin{equation}
s \equiv (pq)^{1/3} \sqrt{X^2+\frac{Y^2}{p^2}  + \frac{Z^2}{q^2}}
\end{equation}
is the sphericalized radius, $r_{s,h}$ is the scale radius, $r_{t,h}=250$ kpc is the truncation radius, $\gamma$ is the slope of the inner halo, $\beta$ is the slope of the outer halo, and $\alpha$ controls how quickly the profile changes between these two limits. This is a generalized NFW profile \citep{Zhao_1996} with an exponential truncation at large radii. We fix the overall density in terms of the circular velocity at $30$ kpc, $v_c(30\,{\rm kpc})$, for the halo. This is roughly where the OC stream gives the best constraint on the Milky Way mass (\citetalias{Koposov+2023}) and avoids a significant degeneracy between the density and scale radius. We note that  \citetalias{Vasiliev+2021} chose to fix the rotation curve at the Sun's location, 8 kpc, and did not leave the overall normalization as a free parameter. The coordinates $\mathbf{X}=(X,Y,Z)$ are aligned with the principal axes of the halo and are related to the Galactocentric Cartesian coordinates $\mathbf{x}=(x,y,z)$ through 
\begin{equation}
\mathbf{X} = \mathbf{R}\mathbf{x}\,,
\end{equation}
where $\mathbf{R}$ is a rotation matrix parametrized with three Euler angles, $\alpha_q$, $\beta_q$, $\gamma_q$:
\[
\mathbf{R} =
\begin{pmatrix}
 c_{\alpha_q} c_{\gamma_q} - s_{\alpha_q} c_{\beta_q} s_{\gamma_q} &  s_{\alpha_q} c_{\gamma_q} + c_{\alpha_q} c_{\beta_q} s_{\gamma_q} & s_{\beta_q} s_{\gamma_q} \\
-c_{\alpha_q} s_{\gamma_q} - s_{\alpha_q} c_{\beta_q} c_{\gamma_q} & -s_{\alpha_q} s_{\gamma_q} + c_{\alpha_q} c_{\beta_q} c_{\gamma_q} & s_{\beta_q} c_{\gamma_q} \\
 s_{\alpha_q} s_{\beta_q} & -c_{\alpha_q} s_{\beta_q} & c_{\beta_q}
\end{pmatrix}
\]
where $c_x,s_x = \cos(x),\sin(x)$ respectively. As in \citetalias{Vasiliev+2021}, we let $(p,q,\beta_q)$ vary with radius, going from $(1,q_{\rm in},0)$ in the inner region to $(p_{\rm out}, q_{\rm out}, \beta_{\rm out})$, with a scaling of 
\begin{equation}
x(r) = \frac{\Big(x_{\rm in}+ x_{\rm out}\frac{r^2}{r_q^2}\Big)}{1+\frac{r^2}{r_q^2}}.
\end{equation}
Thus, in the inner region $(r\ll r_q)$, the halo is axisymmetric and aligned with the disk with flattening $q_{\rm in}$, while in the outskirts it is fully triaxial with an arbitrary orientation. Without loss of generality, we assume $q_{\rm out}\leq1$ and $p_{\rm out}\geq 1$. 

We parametrize the orientation of the halo as follows. First, we have 3 parameters $(x_{\rm NFW},y_{\rm NFW},z_{\rm NFW})$ which define the orientation of the short axis of the outer halo. This orientation is related to the Euler angles as follows:

\begin{equation}
\begin{aligned}
\alpha_q &= \atantwo\left(x_{\rm NFW},\, -y_{\rm NFW}\right), \\
\beta_{\rm out} &= \arccos\left(z_{\rm NFW}/r_{\rm NFW}\right),
\end{aligned}
\end{equation}
and $\gamma_q$ is the roll angle. Since this orientation is independent of the length of this vector, we use the length of this vector, $r_{\rm NFW} = |(x_{\rm NFW},y_{\rm NFW},z_{\rm NFW})|$, as the $q_{\rm out}$ parameter. To avoid the origin, where a small change in position can dramatically change the halo orientation, we require  $\frac{1}{2} < r_{\rm NFW} < \frac{3}{2}$ and set $q_{\rm out} = r_{\rm NFW}-\frac{1}{2}$. Finally, we set the prior on $r_{\rm NFW}$ to be $p(r_{\rm NFW})\propto r_{\rm NFW}^{-2}$, so that the total prior on $r_{\rm NFW}$ is uniform on $(0.5,1.5)$ and thus the prior on $q_{\rm out}$ is uniform on (0,1). We note that \cite{Chemaly+2026} also used a similar approach of parameterizing the halo orientation with a vector and used the radius as the flattening parameter.

We include the LMC, which we model as a truncated NFW profile, 
\begin{equation}
\rho_{\rm LMC}(r) = \frac{\rho_0 r_{s,{\rm LMC}}^3}{r(r+r_{s,{\rm LMC}})^2} \exp\Big( - \frac{r^2}{r_{\rm trunc,\,LMC}^2} \Big)  .
\label{eq:rho_LMC}
\end{equation}
where $r_{s,{\rm LMC}}$ is the scale radius, $r_{\rm trunc,\,LMC}$ is the truncation radius, and $\rho_0$ is the overall density scale. To avoid a strong degeneracy between the density and the scale radius, we instead parameterize the overall density based on the mass within 20 kpc of the LMC, $M_{\rm LMC}(20\,{\rm kpc})$. The value of 20 kpc is chosen since this is roughly the closest approach distance of the LMC to the OC stream, where we expect the LMC to be best constrained (\citetalias{Koposov+2023}). Finally, we fix the LMC's position on the sky to be $(\alpha_{\rm LMC},\delta_{\rm LMC})=(78.76^\circ,-69.19^\circ)$ \citep{vanderMarel+2014}. The proper motions, distance, and radial velocity of the LMC are left as free parameters with priors based on their observations \citep[][respectively]{vanderMarel+2014,Pietrzynski+2019,van_der_Marel+2002}. We account for the reflex motion of the Milky Way in response to the LMC \citep[e.g.][]{Gomez+2015} and for the dynamical friction of the Milky Way on the LMC. For dynamical friction, we use the standard Chandrasekhar dynamical friction \citep{Chandrasekhar_1943} with the Coulomb logarithm calibrated on $N$-body simulations using the results of \cite{Jethwa+2016}. We use a fixed velocity dispersion of $\sigma = 120\kms$ as in \citetalias{Vasiliev+2021}. As in \citetalias{Koposov+2023}, we include a free parameter, $f_{\rm DF}$, which multiplies the dynamical friction and can thus increase it or decrease it. We stress that this is an effective parameter which can account for differences between the assumptions of our model and the real Milky Way-LMC system (e.g., our dynamical friction is tuned on isotropic mergers) and for stronger- or weaker-than-expected dynamical friction.

Finally, as in \citetalias{Koposov+2023}, our model contains five free parameters describing the OC progenitor: its $\phi_2$ coordinate ($\phi_{2,{\rm prog}}$),  proper motions ($\mu^*_{1, {\rm prog}},\mu_{2, {\rm prog}}$), radial velocity ($v_{r,{\rm prog}}$), and its distance ($d_{\rm prog}$). The $\phi_1$ coordinate of the progenitor is fixed to $0^\circ$, which is close to the $6.34^\circ$ chosen in \citetalias{Koposov+2023}.   

Thus, overall we have 12 parameters for the Milky Way, 8 parameters for the LMC, and 5 parameters for the progenitor. These parameters and their priors are given in Table~\ref{tab:priors}. 

\begin{table}
\begin{centering}
\caption{Dynamical model parameters and their corresponding priors for our OC model.}
\begin{tabular}{c|c|c}
\hline
Parameter & Prior & Range \\
\hline OC progenitor (5) & & \\
\hline
$\phi_{\rm 2,\,prog}$ & Uniform & ($-10^\circ$,$10^\circ$) \\
$\mu_{1,\, \rm prog}^*$ & Uniform & ($3,5$) \masyr \\
$\mu_{2,\, \rm prog}$ & Uniform & $(1,3)$ \masyr \\
$v_{r,\, \rm prog}$ & Uniform & ($40,60$) \kms \\
$d_{\rm prog}$ & Uniform & ($10,30$) kpc \\
\hline Milky Way (12) & & \\
\hline $v_{c,30}$ & Uniform & $(150,250)$ \kms \\
$ r_{s,h}$ &  Uniform & $(1,50)$ kpc \\
$\gamma$ & Uniform & ($0,2$) \\
$\beta$ & Uniform & ($2,4$) \\
$\alpha$ & Uniform & ($0.4,3$) \\
$q_{\rm in}$ & Uniform & ($0.5,2$) \\
$q_{\rm out}$ & Uniform & ($0,1$) \\
$p_{\rm out}$ & Uniform & ($1,2$) \\
$r_q$ & Uniform & ($1,100$) kpc \\
$\psi_q$ & Uniform & $(-\frac{\pi}{2},\frac{\pi}{2})$ \\
$x_{\rm NFW}$ & Uniform & $x_{\rm NFW}>0$, Prior on $r_{\rm NFW}$ \\
$y_{\rm NFW}$ & Uniform & Prior on $r_{\rm NFW}$ \\
$z_{\rm NFW}$ & Uniform & Prior on $r_{\rm NFW}$ \\
$r_{\rm NFW}$ & Uniform & $(0.5,1.5)$ \\
\hline LMC (8) & & \\
\hline $M_{\rm LMC}(20\,{\rm kpc})$ & Log Uniform & $(10^8,4\times10^{11})\, \,\Msun$ \\
$r_{s,\,\rm LMC}$ & Uniform & ($1,30$) kpc\\
$r_{\rm trunc,\, LMC}$ & Uniform & ($8.7,200$) kpc \\
$\mu_{\alpha,\, \rm LMC}^*$ & Normal & $1.91\pm0.02$ \masyr \\
$\mu_{\delta,\, \rm LMC}$ & Normal & $0.229\pm0.047$ \masyr \\
$v_{r,\, \rm LMC}$ & Normal & $262.2\pm3.4$ \kms \\
$d_{\rm LMC}$ & Normal & $49.59 \pm 0.547$ kpc \\
$f_{\rm DF}$ & Log Uniform & $(10^{-3},10)$ \\
\hline Nuisance (5) & & \\
\hline $\sigma_{\phi_2}$ & Uniform & ($0^\circ,1^\circ$) \\
$\sigma_{\rm DM}$ & Uniform & ($0,0.25$) \\
$\sigma_{\muone^*}$ & Uniform & ($0,0.25$ \masyr) \\
$\sigma_{\mutwo}$ & Uniform & ($0,0.25$ \masyr) \\
$\sigma_{v_r}$ & Uniform & ($0,30$ \kms) \\
\hline Background (1) & & \\
\hline $f_{\rm bg}$ & Uniform & ($0,1$) \\
\hline
\end{tabular}
\tablecomments{The priors are separated by component, with the number next to each component denoting the number of free parameters. The description of each parameter is provided in Section~\ref{sec:modelling}. For the fits to just the \citetalias{Koposov+2023} data set, we do not include the $f_{\rm bg}$ parameter. Furthermore, we note that $q_{\rm out}$ and $r_{\rm NFW}$ are both derived from $(x_{\rm NFW},y_{\rm NFW},z_{\rm NFW})$.}
\label{tab:priors}
\end{centering}
\end{table}

\subsection{Likelihood definition and exploration}
\label{sec:likelihood}

Our likelihood has two components from the two datasets used. For the component of the stream to the right of $\phi_1 \geq -70^\circ$, we use the dataset from \citetalias{Koposov+2023}. In particular,  we use the nodes for each observable with their respective values and corresponding uncertainties (denoted by $m_{i,{\rm data}}$ and $\sigma_{i,{\rm data}}$, respectively) as the data points. For each spline node, we estimate the mean ($m_{i,{\rm model}}$) and uncertainty on the mean ($\sigma_{i,{\rm model}}$) of our model by fitting a straight line to the simulated particles within 5 deg of the node location. We then define the likelihood as

\begin{eqnarray}
\log \mathcal{L}_i = -\frac{1}{2}\log\left( \sigma_{i,{\rm data}}^2+\sigma_{i,{\rm model}}^2 + \sigma_{\rm nuisance}^2\right) \nonumber \\ - \frac{1}{2} \frac{(m_{i,{\rm model}}-m_{i,{\rm data}})^2}{\sigma_{i,{\rm data}}^2+\sigma_{i,{\rm model}}^2 + \sigma_{\rm nuisance}^2}\,,
\end{eqnarray}
where $\sigma_{\rm nuisance}$ is an extra nuisance parameter introduced in \citetalias{Koposov+2023} for each observable to account for both possible systematics in the data and the model's inability to represent the data. This likelihood is used for the five different observables, which have their own associated $\sigma_{\rm nuisance}$ as a free parameter.

For the individual stars in the kink region, we compute the likelihood differently. First, we note that the particle spray technique is not designed to match the density along the stream and thus, we do not want the likelihood to depend on the density of the model at a given $\phi_1$. Instead, we use the conditional probability $p(\phi_2,v_r|\phi_1,\Omega)$, where $\Omega$ is the selection function. We note that we do not compare the proper motions of these stars with our models due to the large uncertainties. Since we are only evaluating the likelihood of the on-sky position and the radial velocity, our selection function is that the observed star has to sit within our targeted fields, which we treat as circles with a radius of $1.05^\circ$  centered on each pointing. Second, we also include a background model for Milky Way stars, $P_{\rm bg}(\phi_{2},v_{r}|\phi_{1},\Omega)$ and an associated background fraction, $f_{\rm bg}$. For simplicity, we assume that the background model is independent of $\phi_1$. For each star, $i$, we thus have

\begin{eqnarray}
\mathcal{L}_i = &(1-f_{\rm bg})P(\phi_{2,i}, v_{r,i}|\phi_{1,i},\Omega)  \nonumber \\ &+f_{\rm bg} P_{\rm bg}(\phi_{2,i},v_{r,i}|\Omega) .
\end{eqnarray}
For the stream probability, we compute this using a kernel density estimator (KDE), with kernels centered on the model stream members with observables $(\phi^m_{1,j},\phi_{2,j}^m,v_{r,j}^m)$,
\begin{eqnarray}
&&P(\phi_{2,i},v_{r,i}|\phi_{1,i},\Omega) =  \\
 &&\frac{\sum\limits_j \mathcal{N}(\phi_{1,i},\phi_{1,j}^m,h_{\phi_1}) 
 \mathcal{N}(\phi_{2,i},\phi_{2,j}^m,h_{\phi_2})\mathcal{N}(v_{r,i},v_{j}^m,h_{v,i})}{\sum\limits_j \mathcal{N}(\phi_{1,i},\phi_{1,j}^m,h_{\phi_1})
 \sum\limits_k \frac{1}{2}\Big[{\rm erf}\Big(\frac{b_{k,i}-\phi_{2,j}^m}{h_{\phi_2}\sqrt{2}}\Big) -  {\rm erf}\Big(\frac{a_{k,i}-\phi_{2,j}^m}{h_{\phi_2}\sqrt{2}}\Big) \Big]} \nonumber
\end{eqnarray}
where $\mathcal{N}(x,\mu,\sigma)$ is the normal distribution with mean $\mu$ and dispersion $\sigma$ evaluated at $x$, $h_{\phi_1}$ and $h_{\phi_2}$ are the bandwidths in $\phi_1$ and $\phi_2$, $h_{v,i}=\sqrt{h_v^2+\sigma_{v,i}^2}$ where $h_v$ is bandwidth in $v_r$ and $\sigma_{v,i}$ is the observed velocity uncertainty of star $i$, and $(a_{k,i},b_{k,i})$ are the $\phi_2$ intervals inside our observed fields at the given $\phi_{1,i}$. Since our observed fields are circles (see right panel of Fig.~\ref{fig:oc_obs_s5}), these intervals are computed using the chords of the circles for each field and are merged where they overlap. We note that the error functions arise here so that this probability is normalized when integrated over all $\phi_2$ and $v_r$ within our selected regions. 

For the KDE bandwidths, we use $h_{\phi_1}=0.5^\circ$, $h_{\phi_2}=0.3^\circ$, and $h_v=2\,\kms$. These values are comparable to the approach of \cite{Chen+2025b}, which used a value of 0.1 times the standard deviation of the particles in each dimension, which would give $(h_{\phi_1},h_{\phi_2},h_v) = (0.59^\circ,0.33^\circ,3.4\,\kms)$.

For the background probability, we assume this is a Gaussian in $v_r$, uniform in $\phi_2$, and independent of $\phi_1$, which gives

\begin{eqnarray}
&&P_{\rm bg}(\phi_{2,i},v_{r,i}|\Omega) = \frac{\mathcal{N}\left(v_{r,i},v_{r,{\rm bg}},\sqrt{\sigma_{v,{\rm bg}}^2+\sigma_{v,i}^2}\right)}{\sum\limits_k (b_{k,i}-a_{k,i})} ,
\end{eqnarray}
where we set the mean radial velocity of the Milky Way background $v_{r,{\rm bg}}=0\,\kms$ (since we consider radial velocity relative to the galactic standard of rest) and use a velocity dispersion of $\sigma_{v,{\rm bg}}=100\,\kms$.

We explore this likelihood with a Markov Chain Monte Carlo sampler using the \texttt{emcee} package \citep{emcee}. Our priors on all the parameters are given in Table~\ref{tab:priors}. We perform an initial fit to the spline data from \citetalias{Koposov+2023} with 8,000 steps to find a starting point for our fiducial fits. For computational efficiency, we do this with fewer particles than our fiducial run ($20,000$ instead of $40,000$) and with an $l_{\rm max}=4$ multipole expansion for the Milky Way dark matter halo. After this initial run, we start two fits at the full resolution ($40,000$ particles and $l_{\rm max}=12$): one to the \citetalias{Koposov+2023} dataset and one to the kink and the \citetalias{Koposov+2023} dataset. This larger value of $l_{\rm max}$ is needed to accurately describe the flattened dark matter halo (see Appendix~\ref{app:lmax}). We run these for 5,000 steps and discard a burn-in of 3,000 steps, keeping the last 2,000 steps. Over these last 2,000 steps, the ensemble is stationary, with the mean of every parameter changing by less than $0.09\sigma$ and the widths changing by less than 8\%. The results of this fit are shown in Table~
\ref{tab:posteriors} in Appendix~\ref{app:posteriors}, and we will explore these results in the following sections.

\section{Results of fits to the OC stream}
\label{sec:fits}

\subsection{Best fit model}
\label{sec:bf_model}

\begin{figure*}
\centering
\includegraphics[width=\textwidth]{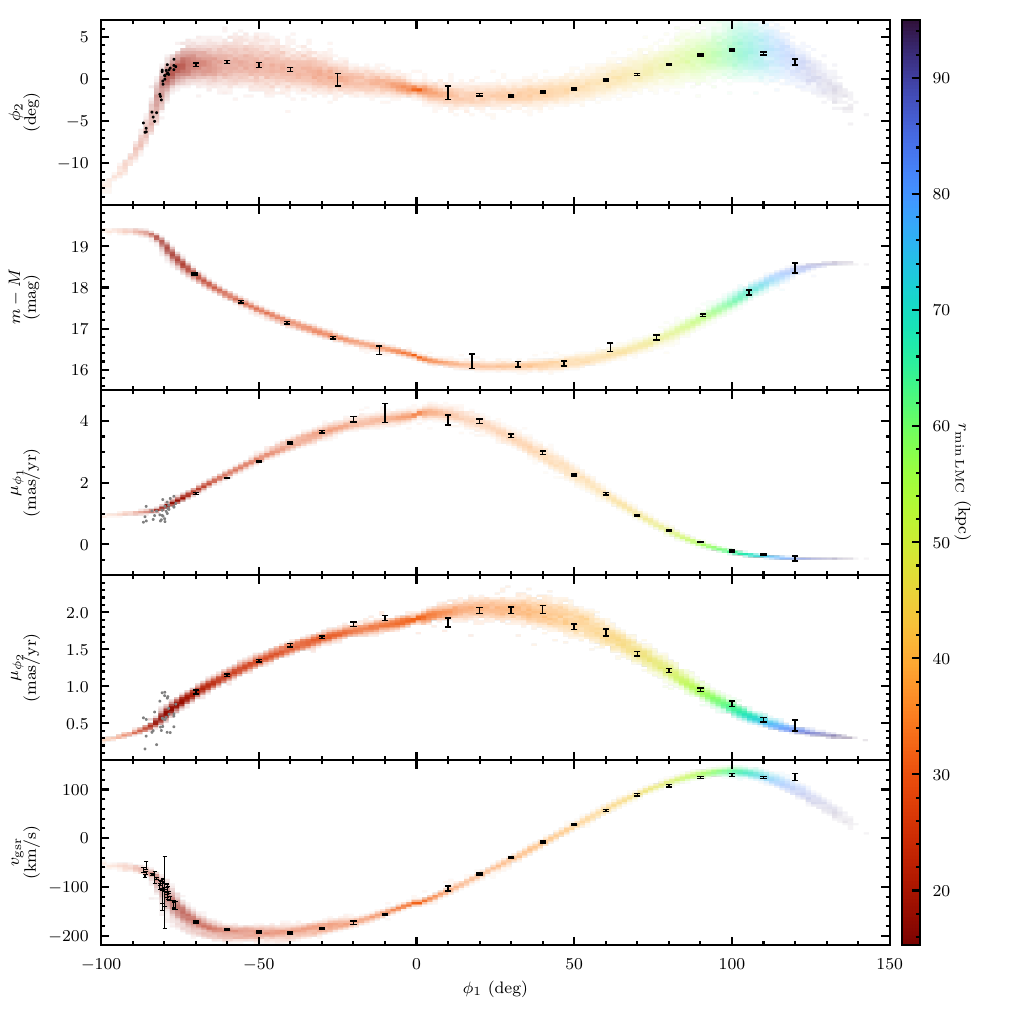}
\caption{Best-fit model of the OC stream. The best-fit model is able to match all of the observed data on the OC stream. From \textit{top} to \textit{bottom}, the panels show the stream observables: angle on the sky, distance modulus, proper motion along the stream, proper motion across the stream, and radial velocity. The black error bars with $\phi_1 \geq -70^\circ$ show the stream measurements from \protect\citetalias{Koposov+2023}. The black points in the top panel and the black error bars in the bottom panel with $\phi_1 < -70^\circ$ show the high-membership-probability ($p_{\rm mem}>0.9$) spectroscopic sample measured in this work. The grey points in the proper motion panels show the observed proper motions of these stars, which are not included in the fit but shown for comparison. }\label{fig:best_fit_Lambda}
\end{figure*}

The best-fit model fit to the kink and the \citetalias{Koposov+2023} dataset is shown in Figure \ref{fig:best_fit_Lambda}. This shows that we can reproduce the entire $\sim210^\circ$ extent of the stream, including the newly detected kink feature. Compared to the results of \citetalias{Koposov+2023}, the use of the triaxial potential allows for a fit to the entire stream with small residuals throughout. Furthermore, we see that the kink feature corresponds to the point of closest approach to the LMC. We explore how this feature is formed in Section~\ref{sec:evolution}. The membership probability of the spectroscopic sample can be found in Appendix~\ref{app:member_catalogue} (Table~\ref{tab:oc_members}), where we see a clear separation, with 9 stars having membership probability below 0.01 and the remaining 32 having membership probability above 0.8. 

\begin{figure}
\centering
\includegraphics[width=\columnwidth]{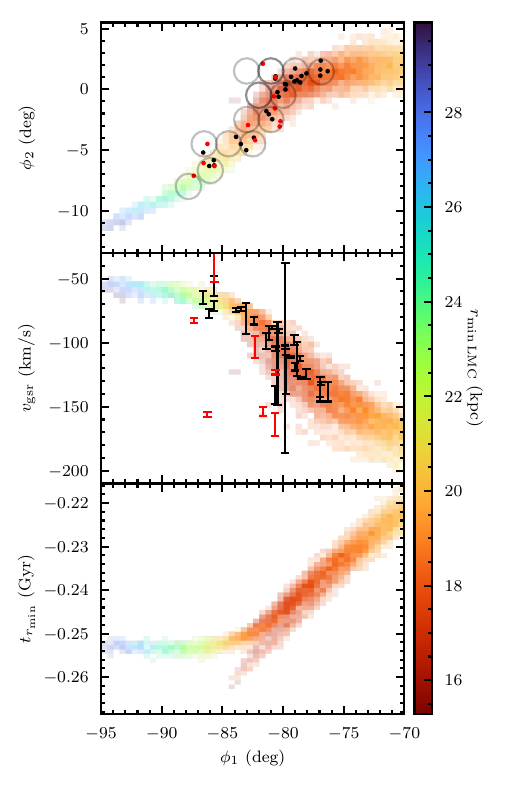}
\caption{Zoom-in on the kink region of the best-fit model of the OC stream. The top panel shows the stream on the sky. The histogram shows the model coloured by the closest approach to the LMC. The black points show the high-probability ($p_{\rm mem}>0.9$) members, the red points show the likely Milky Way members, and the grey circles show the observed fields. The middle panel shows the radial velocity along the stream, and the black (red) error bars show the high (low) probability members with their associated uncertainties. The bottom panel shows the time of closest approach along the stream. }\label{fig:best_fit_zoom}
\end{figure}

To better show the kink feature, we show a zoom-in of the kink region in Figure~\ref{fig:best_fit_zoom}. This shows the likely stream members in black and the likely foreground stars in red. We use a conservative membership probability threshold of $p_{\rm mem}>0.9$, which excludes 3 stars with $0.8 < p_{\rm mem} < 0.9$. For this best-fit model, the closest approach of $\sim 15$ kpc occurs on the upper edge of the kink feature and occurs $\sim260$ Myr ago. We note that the spur-like feature in the bottom panel (at $\phi_1 \sim -84^\circ$, $t_{\rm r_{min}}\sim-0.26$ Gyr) arises because the LMC's closest approach occurs near the stream's apocenter where the stream's epicyclic feathers are most prominent \citep[e.g.][]{Kuepper+2012}. We discuss this further in the following section.

Finally, we note that our best-fit model can reproduce the smooth turnover in the kink region. This is somewhat unsurprising since these models were fit to data from the kink region. However, this is in contrast to the sharper kinks seen in previous works \citep[e.g.][and \citetalias{Koposov+2023} shown in Fig.~\ref{fig:oc_obs_rrl}]{Erkal+2019}. In Appendix~\ref{app:kink_spline}, we explore how the kink looks in the fits that only fit the dataset from \citetalias{Koposov+2023} and find that our more flexible potential is able to roughly reproduce the kink's location and morphology.

\subsection{Evolution of the OC stream}
\label{sec:evolution}

Using the best-fit model of the OC stream from Section~\ref{sec:bf_model}, we can now understand how this kink feature was formed. From previous work \citep[e.g.][]{Erkal+2019,Shipp_etal_2021,Koposov+2023}, it has been clear that the left portion of the stream ($\phi_1 < 0$) was kicked upward (in the plane of the stream) by a close passage with the LMC. This results in a striking misalignment of the proper motion of the stars in this portion of the stream with the stream track. The newly discovered kink sits beyond this region.

\begin{figure*}
\centering
\includegraphics[width=\textwidth]{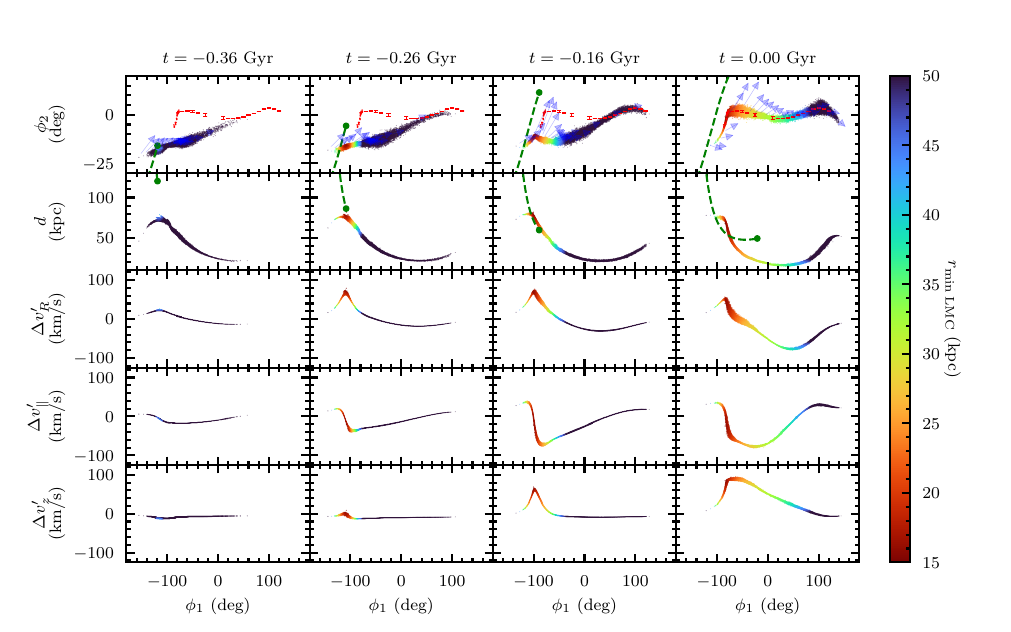}
\caption{Evolution of the OC stream in observable space and velocity kicks. Each column shows a different moment in time. From top to bottom, the rows show the stream on the sky, the distance to the stream, the velocity kick in the radial direction ($\Delta v_R^\prime$), the velocity kick along the stream ($\Delta v_\parallel^\prime$), and the velocity kick out of the stream plane ($\Delta v_z^\prime$). See Section~\ref{sec:evolution} for the definition of these directions. For this best-fit model, the closest approach occurs at $t=-0.26$ Gyr. From left to right, the columns show the stream 100 Myr before the closest approach, at the closest approach, 100 Myr after the closest approach, and at the present day. In the top panel, the red points show the observed location of the OC stream. The blue arrows in the top panel show the reflex-corrected proper motions of the model particles. The green dot and green dashed line in the top two panels show the LMC's location and its past orbit, respectively. Overall, this figure shows that the vertical velocity kick applied by the LMC (bottom row) primarily occurs after the closest approach. A movie showing this evolution is available \href{https://youtu.be/3Hnlb1ifgXk}{here}.}\label{fig:oc_dv}
\end{figure*}

In order to understand how the kink was formed, we now explore how the velocity kicks imparted by the LMC have built up over time. In Figure~\ref{fig:oc_dv} we show the velocity kicks experienced by the stream at four different snapshots. We compute the velocity kick due to the LMC by summing its acceleration on each particle at each timestep. At each time, we project the velocity kicks onto coordinates aligned with the stream plane to aid in the interpretation. In particular, we use the transformation

\begin{equation}
\label{eq:stream_plane}
\begin{pmatrix}
 x^\prime  \\  y^\prime \\ z^\prime
\end{pmatrix} = R^{\phi_1,\phi_2}_{\alpha, \delta} A_G^T\begin{pmatrix}
 x \\ y \\ z
\end{pmatrix},
\end{equation}
where $R^{\phi_1,\phi_2}_{\alpha, \delta}$ is the rotation matrix to convert from $\alpha,\delta$ into the $\phi_1,\phi_2$ coordinate system, $A_G$ is the Galactic coordinate transformation matrix which converts from $\alpha,\delta$ into the Galactic coordinates ($l,b$), ($x,y,z$) are the Galactic Cartesian coordinates, and ($x^\prime, y^\prime, z^\prime$) are the Cartesian coordinates aligned with the plane of the stream. This transformation rotates vectors in Galactic Cartesian coordinates into vectors in coordinates aligned with the stream. Thus, we can similarly rotate the velocity vector:

\begin{equation}
\begin{pmatrix}
 v_x^\prime \\  v_y^\prime \\ v_z^\prime
\end{pmatrix} = R^{\phi_1,\phi_2}_{\alpha, \delta} A_G^T\begin{pmatrix}
 v_x \\ v_y \\ v_z
\end{pmatrix},
\end{equation}
where $(v_x,v_y,v_z)$ are the Galactic Cartesian velocities and $(v^\prime_x,v^\prime_y,v^\prime_z)$ are the Cartesian velocities in the stream plane.

For simplicity, we now convert these velocities into cylindrical coordinates. For the in-plane components, we compute the radial component, 

\begin{equation}
v^\prime_{R} = v^\prime_x \cos \phi_1  + v_y^\prime \sin \phi_1,
\end{equation}
and the tangential component: 
\begin{equation}
v^\prime_{\parallel} = -v^\prime_x \sin\phi_1 + v_y^\prime \cos\phi_1
\end{equation}
Finally, we denote the out-of-plane velocity as $v^\prime_{z}$.

In Figure~\ref{fig:oc_dv} we show the velocity kicks the stream has experienced at four different times: at the present day, at the time of closest approach, and 100 Myr before and after the closest approach. This plot shows that the vertical velocity kick (bottom panel) is quite small at the time of closest approach. However, it builds up over time and is significantly stronger at the present day. In contrast, the kicks in the plane of the stream are strong even at the time of closest approach, especially $v_R^\prime$. In the tangential component, $v_\parallel^\prime$, we see the tell-tale velocity signature of a flyby where the material behind the closest approach is accelerated while the material ahead of the closest approach is decelerated \citep[e.g.][]{Yoon+2011,Carlberg_2013,Erkal_Belokurov_2015}. In the future, this velocity kick will create a large gap in this region as the accelerated material now has a longer orbital period and the decelerated material has a shorter orbital period. 

\begin{figure*}
\centering
\includegraphics[width=\textwidth]{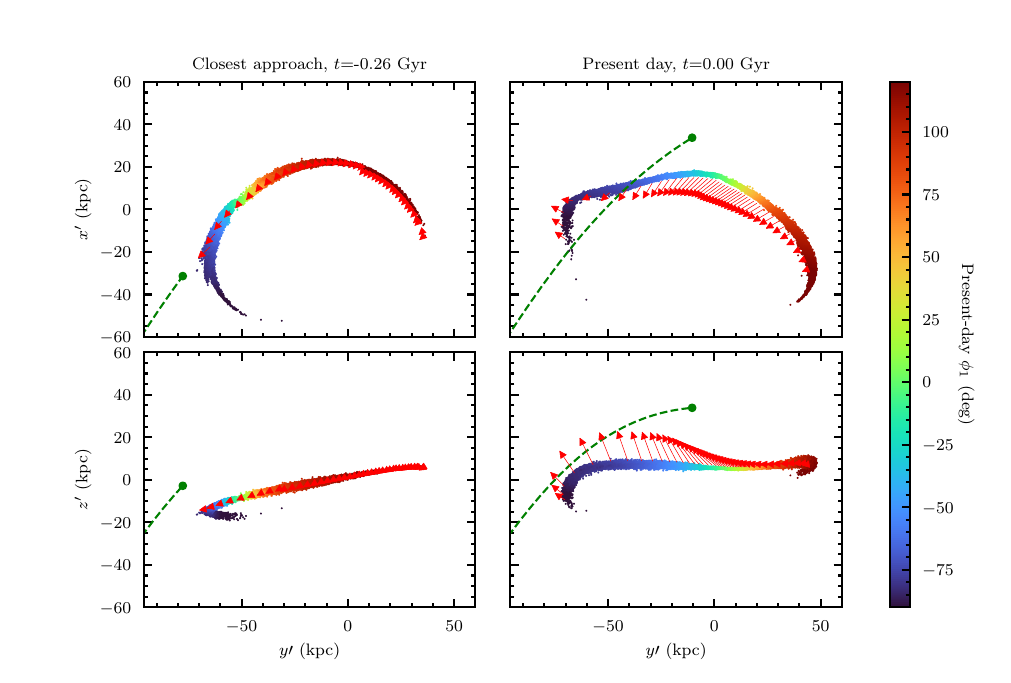}
\caption{Evolution of the OC stream in 3d. The left column shows the stream at the time of closest approach, and the right column shows the present-day stream. The top row shows a top-down view of the stream plane while the bottom row shows a side-on view of the stream plane. In each panel, the colours show the present-day $\phi_1$ coordinates of each stream particle. The vectors in each panel show the velocity kicks due to the LMC, the green point shows the LMC's location at each time, and the dashed-green line shows the past orbit of the LMC. The combined view shows that the LMC approaches the OC stream close to the stream's apocenter and near the plane of the stream. The LMC then passes over the stream close to $\phi_1 \sim -75^\circ$. After this, it runs nearly parallel to the stream, which results in the large out-of-plane velocity kick. The kink discovered in this work corresponds to the material which was heading towards apocenter as the LMC approached and thus received a small perturbation from the LMC. A movie showing this evolution is available \href{https://youtu.be/_ShWWFFnxys}{here}. }\label{fig:oc_evolution}
\end{figure*}

Next, in Figure~\ref{fig:oc_evolution} we show how the OC evolves in coordinates aligned with the stream plane, i.e., the coordinates introduced in Equation~\ref{eq:stream_plane}. From this figure, it is clear that at the closest approach, the LMC has just passed above the plane of the stream. At this moment in time, the stars in the trailing arm of the OC stream, present-day $\phi_1 \leq -85^\circ$, are still approaching their apocenter and thus will not have any close encounter with the LMC. In contrast, the LMC passes over stars further along the stream, present-day $\phi_1 \geq -75^\circ$, thus pulling a substantial chunk of the stream upwards.  The kink feature is due to the combination of these two effects. If the LMC passage was near parallel with the stream but the stream did not have an apocenter near this location, then the entire stream would be pulled up without a sharp kink. Alternatively, if the LMC's passage was perpendicular to the stream, it would pull up a portion of the stream and leave the surrounding parts of the stream closer to their original plane. We note that the upper left panel of Figure~\ref{fig:oc_evolution} also shows the epicyclic feathers in the trailing arm of the stream (blue colour) which correspond to the spur-like feature in the closest approach time seen in Figure~\ref{fig:best_fit_zoom}.

\begin{figure*}[ht]
    \centering

    \begin{minipage}{0.48\textwidth}
        \centering
        \includegraphics[width=\linewidth]{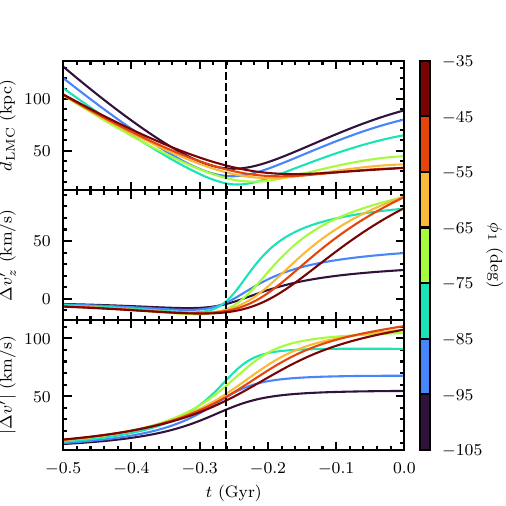}
    \end{minipage}
    \hfill
    \begin{minipage}{0.48\textwidth}
        \centering
        \includegraphics[width=\linewidth]{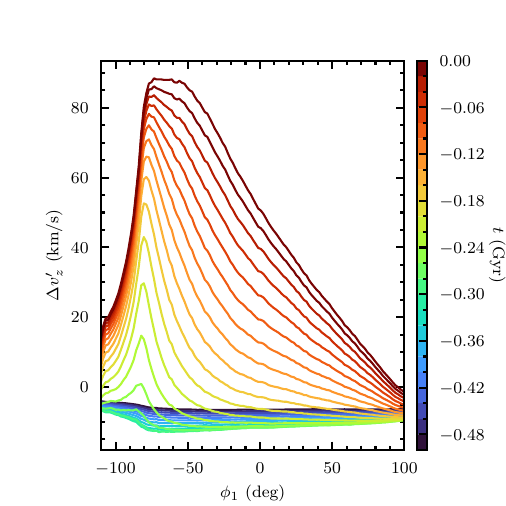}
    \end{minipage}

    \caption{Velocity kicks imparted by the LMC as a function of time and as a function of $\phi_1$. \textit{Left panel} shows the approach distance to the LMC and the velocity kicks for various present-day values of $\phi_1$. This shows that the region around $\phi=-80^\circ$ passed closest to the LMC and was kicked the hardest early on. At later times, the regions further to the right, e.g.\ $\phi_1\geq-60^\circ$, stay close to the LMC and continue to be accelerated upwards. \textit{Right panel} shows the velocity kick in the $\phi_2$ direction as a function of the present-day $\phi_1$ coordinate at different times. This shows that the stream is initially kicked strongest at $\phi_1 \sim -80^\circ$, but as the LMC flies past the stream, the strongly kicked region becomes larger.}
    \label{fig:lmc_v3_kicks}
\end{figure*}

Finally, to better understand the pattern of velocity kicks during the LMC's passage, in Figure~\ref{fig:lmc_v3_kicks} we show how the kicks are built up over time. This shows that the out-of-plane kicks are initially strongest at the point of closest approach ($-85^\circ < \phi_1 < -75^\circ)$. Despite the kicks being the strongest initially in this region, the LMC has a glancing passage in this region and then continues to a larger distance. Further to the right, e.g.\ $\phi_1 > -55^\circ$, the LMC's trajectory at late times is almost parallel to the stream. As a result, the kicks in this region continue to grow to the present day. However, to the left of the point of closest approach $\phi_1 < -85^\circ$, the kicks are significantly smaller and the LMC only has a glancing passage with the stream.

\subsection{Past orbit of LMC and dynamical friction}

The kink feature we have discovered in this work contains the region where the stream has its closest approach with the LMC. Reproducing the morphology of this feature requires reproducing the flyby of the LMC and the stream, and thus this feature allows us to constrain the LMC's past trajectory. Excitingly, this past orbit is also sensitive to the dynamical friction experienced by the LMC. \citetalias{Koposov+2023} explored both of these quantities but now we can examine how much the kink feature improves this constraint.

\begin{figure*}
\centering
\includegraphics[width=\textwidth]{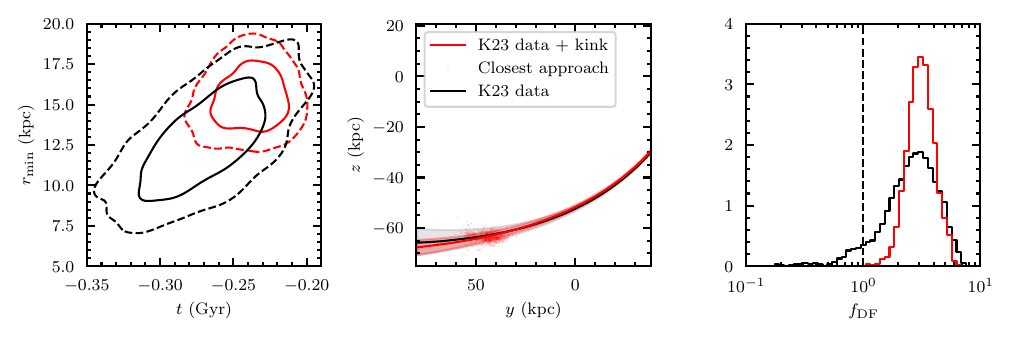}
\caption{Closest approach between the LMC and the OC stream, past orbit of the LMC, and inference of dynamical friction. The left panel shows the relative distance and time of closest approach between the LMC and the OC stream. The black contours ($1$ and $2\sigma$) show the closest approach of fits to the K23 data (i.e., without the kink) and the red contours show the closest approach including the kink. The latter gives a closest approach of $r_{\rm min}=15.4^{+1.5}_{-1.4}$ kpc at $t=-238^{+16}_{-20}$ Myr. This shows that reproducing the kink feature requires a precise flyby of the LMC with respect to the OC stream and hence allows us to better constrain the LMC's past orbit. The middle panel shows the inference of the LMC's past orbit over the past 400 Myr. The red curve shows the past orbit inferred from our fit to the \citetalias{Koposov+2023} dataset and the kink, and the black curve shows the fit to just the \citetalias{Koposov+2023} dataset. The shaded bands show the 1$\sigma$ uncertainty of these curves estimated from 1,000 realizations. The red points show the LMC's location at the closest approach in the fits, including the kink. The right panel shows the dynamical friction on the LMC inferred from the fits to the OC stream. Using just the data from K23, we obtain a value of $\log_{10} f_{\rm DF} = 0.43^{+0.20}_{-0.25}$. Including the kink, we measure a value of $\log_{10} f_{\rm DF} = 0.49^{+0.12}_{-0.11}$.}\label{fig:orbit_and_df}
\end{figure*}

First, we explore the distance and time of closest approach between the LMC and the OC stream. In order to do this, we take 1000 realizations of our models, which are fit to the \citetalias{Koposov+2023} data set and to the \citetalias{Koposov+2023} data set with the kink. In the left panel of Figure~\ref{fig:orbit_and_df} we compare the approach distances and times inferred from these two datasets. This shows that the fits to the kink prefer more distant and more recent impacts with the LMC than the fits to the rest of the stream. We note that the impact time of $t=-238^{+16}_{-20}$ Myr is slightly discrepant with our best-fit model, which has a closest passage at $t=-260$ Myr. However, Figure~\ref{fig:orbit_and_df} shows that it still sits within $1\sigma$ of the median value due to the correlation between the approach time and distance of closest approach.

This precise flyby suggests that fits to the kink should allow for better constraints on the LMC's past orbit and the dynamical friction it has experienced. In the left panel of Figure~\ref{fig:orbit_and_df}, we show the constraint on the past orbit of the LMC by taking the same 1,000 realizations from above and 
showing the spread in the past orbit. Adding the kink into the fit reduces the past uncertainty on the LMC's past orbit by almost a factor of two at the time of closest approach. 

In the right panel of Figure~\ref{fig:orbit_and_df}, we show the constraint on the dynamical friction experienced by the LMC. As described in Section~\ref{sec:modelling_setup}, we parameterize the strength of the dynamical friction in terms of a multiplier, $f_{\rm DF}$, on the expected Chandrasekhar dynamical friction \citep{Chandrasekhar_1943}. As expected from the constraint on the past orbit of the LMC, adding the kink improves how well this parameter is constrained. The preferred dynamical friction is $3.1^{+0.9}_{-0.7}$ times stronger than expected from the Chandrasekhar formalism. We discuss the implications of this further in Section~\ref{sec:DF_discussion}.

\subsection{Inference on the Milky Way and the LMC potential}
\label{sec:mw+lmc_pot}

\begin{figure}
\centering
\includegraphics[width=\columnwidth]{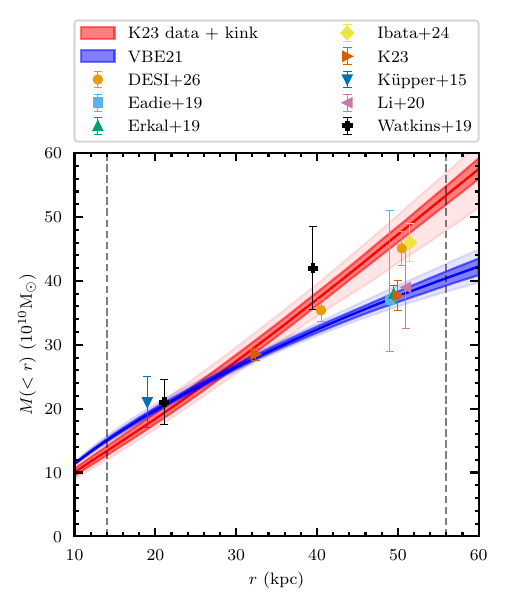}
\caption{Mass inferred for the Milky Way compared to literature values. The sources are \citet{DESI+26,Eadie+2019,Erkal+2019,Ibata+24}; \citetalias{Koposov+2023}; \citet{Kuepper+2015,Li+2020,Watkins+2019}. These data come from a range of sources spanning stellar streams, globular cluster kinematics, and stellar halo kinematics. We note that at 40 kpc and 50 kpc, the observed data have been shifted horizontally to avoid them overlapping. While the masses inferred with the OC stream (\citetalias{Koposov+2023} data + kink, red band) and the Sgr stream (\citetalias{Vasiliev+2021}, blue band) are broadly consistent with the literature, they are inconsistent with each other, especially at large radii, $r> \gtrsim 40$ kpc.  }\label{fig:mw_mass}
\end{figure}

In addition to measuring the past orbit of the LMC, our fits also constrain the potential of both the Milky Way and the LMC. In Figure~\ref{fig:mw_mass} we show the enclosed mass inferred for the Milky Way. We note that this is done with the spherically enclosed mass. Since the potential is flattened, we also investigated the mean acceleration averaged over rings in the stream plane but found a broadly similar result. For comparison, we also show the inferred mass from literature measurements and the posterior chains from the fits to Sagittarius from \citetalias{Vasiliev+2021}. Interestingly, while the inferred Milky Way mass is broadly consistent with the past measurements, the masses inferred from fits to the OC stream and the Sagittarius stream are inconsistent with each other beyond $\sim 40$ kpc. We do not show the results of the fit to the \citetalias{Koposov+2023} dataset, since they are a close match to the full fit. For a quantitative comparison, the enclosed mass at 15, 30, and 50 kpc is given in Table~\ref{tab:posteriors}.

\begin{figure*}
\centering
\includegraphics[width=\textwidth]{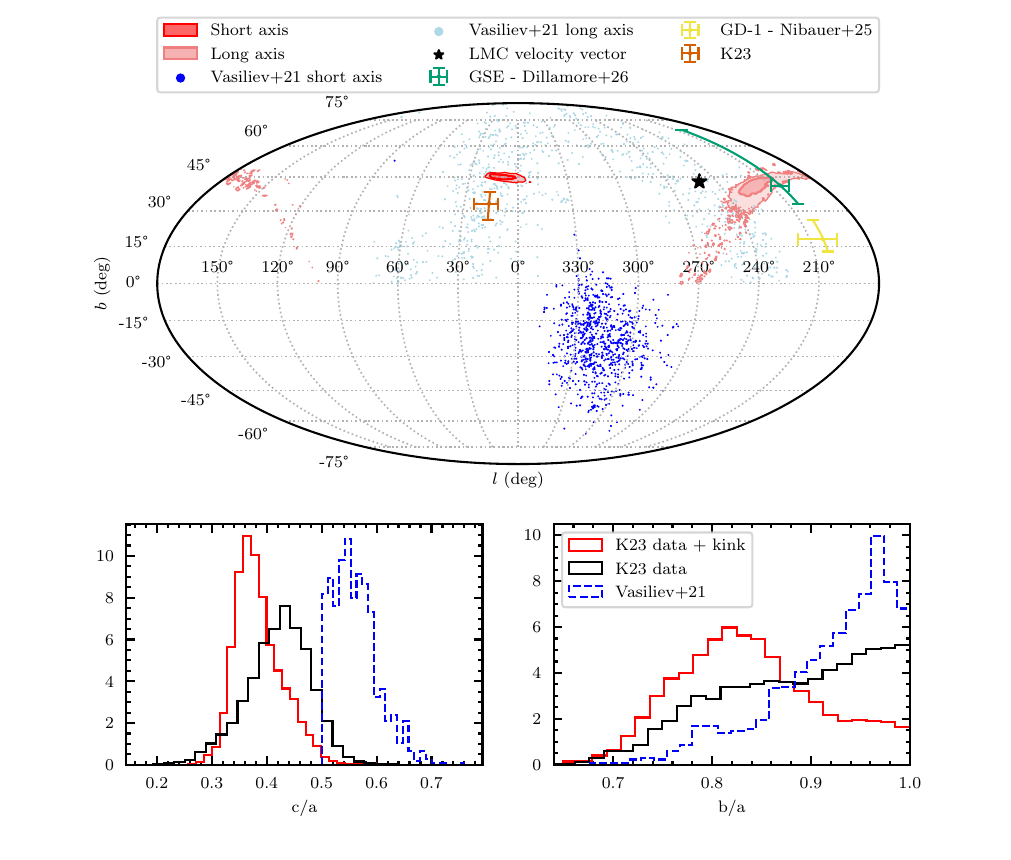}
\caption{Orientation and shape of the Milky Way halo inferred from the OC stream. The top panel shows the orientation in Galactic coordinates. The red (light red) contours show the short (long) axis of the halo inferred in this work. The blue (light blue) points show the short (long) axis of the halo inferred in \protect\citetalias{Vasiliev+2021}. The black star shows the present-day velocity vector of the LMC, the green error bar shows the orientation of the dark matter halo inferred in \protect\citep{Dillamore&Sanders_2026}, the yellow error bar shows the long axis inferred from fitting GD-1 \citep{Nibauer+2025}, and the orange error bar shows the short axis inferred in \citetalias{Koposov+2023}. The bottom left (right) panel shows the axis ratio of the short (intermediate) axis to the long axis.}\label{fig:mw_halo_orientation}
\end{figure*}

Next, in Figure~\ref{fig:mw_halo_orientation}, we show the inferred orientation and flattening of the Milky Way halo. Interestingly, we find that the orientation of the halo inferred with the OC stream is strikingly different from that inferred from the Sagittarius stream (\citetalias{Vasiliev+2021}). This disagreement was also seen in \citetalias{Koposov+2023}; however, in that work the authors used an axisymmetric halo for the Milky Way. Here, we use precisely the same twisted triaxial halo as \citetalias{Vasiliev+2021}, which allows for a more direct comparison. With these updated fits, we find that while the long axis of our triaxial halo is somewhat consistent with the uncertain long axis in \citetalias{Vasiliev+2021}, the short axis is strongly misaligned. Furthermore, our halo is significantly more flattened with $c/a\sim0.38$ versus $c/a\sim0.56$ in \citetalias{Vasiliev+2021}. That said, we note that the prior on $c/a$ in \citetalias{Vasiliev+2021} required $0.5 < c/a < 1$, thus excluding very flattened haloes. We show the LMC's present-day velocity vector for reference, which is somewhat close to the long axis we infer. Overall, we find that OC and Sagittarius prefer a different Milky Way halo shape. 

\begin{figure}
\centering
\includegraphics[width=\columnwidth]{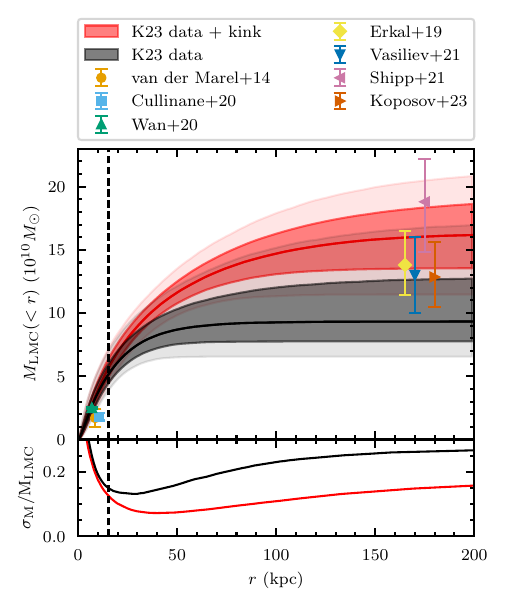}
\caption{Mass inferred for the LMC. Top panel shows the mass enclosed profile of the LMC. The red (black) line shows the median inferred LMC profile for the fits to the \citetalias{Koposov+2023} data and the kink (\citetalias{Koposov+2023} data). The red and black shaded regions show the corresponding 1$-$ and 2$-\sigma$ spread on these profiles. The vertical dashed black line shows the median closest approach distance of 15.4 kpc. Our measurements are consistent with previous total mass measurements of the LMC by \cite{Erkal+2019}, \citetalias{Vasiliev+2021}, \cite{Shipp_etal_2021}, and \citetalias{Koposov+2023}. We also show measurements based on disk kinematics from \cite{vanderMarel+2014}, \cite{Cullinane+2020}, and \cite{Wan+2020}. Bottom panel shows the fractional uncertainty of the enclosed LMC mass. This shows that the kink feature allows for a more precise measurement of the LMC mass and prefers a more extended LMC. }\label{fig:lmc_mass}
\end{figure}

Finally, in Figure~\ref{fig:lmc_mass} we show the LMC mass inferred from our two fits to the OC stream. While both of these broadly match the total LMC mass inferred in the literature, the fits to the OC stream including the kink feature prefer a more extended LMC. This is likely due to the more distant passages in the fits with the kink (see left panel of Fig.~\ref{fig:orbit_and_df}). It also shows that the inclusion of the kink improves the precision of the inferred LMC mass. We note that the functional form of the potential we use for the LMC is restrictive (see Eq.~\ref{eq:rho_LMC}) since it is an NFW halo with a truncation. Our fits also constrain the extent of the LMC through the truncation radius parameter. As in \citetalias{Koposov+2023}, our fits prefer an extended LMC (see Table~\ref{tab:posteriors}), suggesting it was accreted onto the Milky Way with a substantial dark matter halo. 

We note that \cite{Warren+2025} recently showed that differences between $N$-body models and particle spray models of streams could significantly bias the inferred potentials. We perform a mock test of our fit against an $N$-body model in Appendix~\ref{app:N-body_model} and find that there is no significant bias in our parameters. Thus, the inference here should be robust against this effect. 

\section{Discussion}
\label{sec:disc}

\subsection{Dynamical friction measurement}
\label{sec:DF_discussion}

The results of this work show that the kink in the OC stream allows us to better constrain the LMC's past orbit. Most interestingly, these fits suggest that the dynamical friction experienced by the LMC was stronger than expected. This strong dynamical friction also forces the LMC to be on its first approach to the Milky Way \citep[e.g.][]{Besla+2007} and suggests the second approach scenario \citep[][]{Vasiliev_2024} is unlikely. However, the interpretation of this result is made difficult by the fact that our models are quite simple. For example, our models do not account for the deformations of the Milky Way and LMC. Previous studies have shown that these deformations should have a substantial effect on the OC stream \citep{Lilleengen_etal_2023}. As a result, our fits may be biased.

Interestingly, fits to the Milky Way stellar halo in the presence of the LMC also prefer larger-than-expected dynamical friction \citep[e.g.\ see Fig.\ A1-A3 in][]{Brooks+2026_data}. This is especially relevant since the assumptions of \cite{Brooks+2026_data} are similar to those of this work in that they treat the potentials of the Milky Way and LMC as rigid bodies and ignore their deformation. Furthermore, we note that the method of \cite{Brooks+2026_data} was tested in \cite{Brooks+2026_model} against both isolated $N$-body and cosmological simulations. While they could correctly infer the dynamical friction in their $N$-body tests, they found their inferred dynamical friction was significantly stronger in the cosmological simulations. This suggests that at least in their approach, the deformations are not the cause of the stronger-than-expected dynamical friction.

Comparisons between cosmological simulations and isolated simulations of LMC-like accretions suggest that the orbit of the LMC decays faster in cosmological simulations \citep[e.g.][]{Read+2008} than expected. \cite{Read+2008} suggested this difference could be due to the fact that large satellites are accreted with additional material along the same filament, which can enhance dynamical friction. More work is needed to understand exactly why this is the case, but the fits to the OC stream in this work are sensitive to the past $\sim300$ Myr of the LMC's orbit and would thus be sensitive to such a difference. Other tracers are also sensitive to the past orbit of the LMC, e.g., hypervelocity stars ejected from the LMC \citep{Han_etal_2025}, and could thus serve as a complementary probe.

Furthermore, we note that the Coulomb logarithm used in this work from \cite{Jethwa+2016} was tuned on merging haloes with isotropic velocity distributions. However, several works have also explored how the orbits in a merger are affected by the anisotropy of their velocity distributions \citep[e.g.][]{Saleh_Barnes_2023,Vasiliev_2024}. They find that velocity anisotropy leads to faster merging and thus larger dynamical friction. In addition, a number of works have also explored whether the Chandrasekhar dynamical friction formalism is applicable for sufficiently massive mergers \citep{Weinberg_1989,Amorisco_2017, Trelles_etal_2022, Vasiliev_2022}.

Taken at face value, our dynamical friction measurement would have implications for alternative forms of dark matter. For example, in Self-Interacting Dark Matter (SIDM), at sufficiently high cross-sections, ram pressure from the self-interactions can be comparable in strength to dynamical friction \citep[see Fig.~S1 of][]{Slone_etal_2023}. In contrast, in fuzzy dark matter, dynamical friction can be weaker than expected; however, the LMC lies in the classical regime where Chandrasekhar dynamical friction is expected to hold \citep{Lancaster+2020}. 

Finally, we note that our inference of dynamical friction also has implications for alternative gravity models, e.g., Modified Newtonian Dynamics \citep[MOND, ][]{Milgrom_1983,Beckenstein+1984}. \cite{Iorio+2010} integrated the LMC and SMC assuming MOND and found very different trajectories, with the LMC being bound to the Milky Way in the past since there is little material in the outskirts without dark matter to provide dynamical friction. More work is needed to fully understand the implications of our work for alternative gravity models.

\subsection{Implications of the inferred Milky Way halo shape}

The halo shape we infer in Section~\ref{sec:mw+lmc_pot} has many interesting implications. First, the long axis is aligned with the long axis needed to support the debris of GSE \citep[][]{Dillamore&Sanders_2026}. This halo orientation was also predicted by \cite{Han+2022}, who showed that without it, the GSE debris would quickly mix and not retain the observed structure. Finally, a similar alignment has also been suggested from fits to the GD-1 stream by \cite{Nibauer+2025}. 

However, we note that the shape and alignment of our halo are in tension with cosmological simulations. For example, compared to the distribution of shapes and alignments in the inner regions of Auriga haloes \citep{Prada+2019}, our short axis is more misaligned with the disk than 26 of the 30 haloes. Furthermore, our short axis of $c/a\sim0.38$ is more flattened than all 30 haloes once baryons are included (see their Fig.~6 and 11, respectively). Similarly, our short axis ratio is an outlier compared to Milky Way-analogues in the Illustris simulation once baryons are added (see their Fig.~9). We also note that although our halo is twisted and the inner region is aligned with the disk, we constrain the transition between this aligned region and the outer, triaxial halo, to be within 7.4 kpc at 95\% confidence (see Table~\ref{tab:posteriors}). This would likely make the disk unstable; and indeed, \cite{Debattista+2013} showed that the Milky Way disk would quickly realign with the short or long axis in this case. Finally, as emphasized in Section~\ref{sec:mw+lmc_pot}, the halo we infer here is significantly different from that inferred for the Sagittarius stream in \citetalias{Vasiliev+2021}, suggesting the streams live in different effective potentials. To further emphasize this point, in Appendix~\ref{app:accel} we show how different the acceleration fields out of the stream plane are in samples from our fits and from \citetalias{Vasiliev+2021}.

One likely reason for this difference in the effective potential is the deformation of the Milky Way and LMC in the presence of each other \citep[e.g.][]{Laporte+2018,Garavito-Camargo+2019}. \cite{Lilleengen_etal_2023} showed that these deformations can change the OC stream by significantly more than the uncertainties on its observables. This was driven by the dipole mode of the Milky Way and the quadrupole mode of the LMC. This was also shown in \cite{Brooks+2024,Brooks+2025}, who found a similar effect. We note that these works all used isolated $N$-body simulations of the Milky Way-LMC merger. However, \cite{Arora_etal_2025} showed that the LMC's effect is even stronger in cosmological simulations due to environmental effects, and thus the effect of the OC is likely even larger than previously predicted. More work is needed to understand how these deformations bias the inferred potential.

\subsection{Effect of the Small Magellanic Cloud}
\label{sec:smc_effect}

Given the OC stream's close passage with the LMC, the Small Magellanic Cloud (SMC) could also possibly perturb the stream. To test this, we take our best-fit model from Section~\ref{sec:bf_model}, and add in the SMC. We treat the SMC as a truncated Hernquist profile \citep{Hernquist_1990} with a mass of $3\times10^{9} \Msun$, a scale radius of 1.389 kpc, and a truncation radius of 5 kpc. These are chosen to give an enclosed mass within 3 kpc of $2.4\times10^9 \Msun$, matching the mass inferred from the HI rotation curve \citep{Staminirovic+2004}. The truncation radius sits within the range of present-day tidal radii estimated for the SMC in \cite{Almeida+2024}. For the present-day phase-space coordinates, we use the distance from \cite{Cioni+2000}, proper motions from \cite{Zivick+2018}, and the radial velocity from \cite{Harris+2006}.

With these parameters, we find the SMC shifts the trailing arm ($\phi_1 \leq -40^\circ$) by $0.7^\circ-1.1^\circ$ but has little effect on the other observables. This is significantly larger than the uncertainty on the mean for the track measurements from \citetalias{Koposov+2023} in this region, which ranges from $0.19^\circ-0.30^\circ$. This change is also reflected in the log-likelihood, which drops by 47.2, with almost all of this change coming from the track term.

In order to assess how much this SMC could affect our fits, we take our best-fit model with this SMC added and try to maximize the likelihood with a local search in parameter space. We do this using the Covariance Matrix Adaptation-Evolutionary Strategy \citep[CMA-ES,][]{Hansen+2001,Hansen+2003}. This approach has been shown to be useful in maximizing noisy objective functions \citep{Hansen_2016}. We use the package \texttt{pycma} from \cite{Hansen+2019}. In this approach, we vary all of the parameters in our model. As a control sample, we also use this technique to find a best-fit model without the SMC, starting from our best fit in Section~\ref{sec:bf_model}. This technique uses coordinates which are scaled by the standard deviation of each parameter and the initial step used is one standard deviation. We use a population of 32 candidates per generation with the prior ranges as bounds. We use \textsc{pycma}'s \texttt{tolfun} as a stopping criterion with a tolerance of 1 in the log posterior. This value is comparable to our scatter from changing the random seed in our particle spray routine, $1.24$, and thus a stricter tolerance would mainly fit the particle noise of our model. We use the same setup as the fits in Section~\ref{sec:modelling}, with 40,000 particles per stream and a fixed random seed. The search converged after 580 generations ($19,000$ evaluations). The control test found a solution very similar to our best-fit model. The biggest change when adding the SMC was a decrease of $0.68\sigma$ in the dynamical friction parameter from 2.65 to 2.08 from our best-fit value, and the median change of the parameters is $0.21\sigma$. To evaluate how the likelihood changes once the SMC is added, we take the best-fit parameters with the SMC and evaluate the likelihood 10 times with different random seeds. We do the same for the control and find an improvement in log-likelihood of $9.5$, which suggests the SMC's influence may be testable with the data. In summary, we expect the SMC will not substantially affect the fits presented in this work, but its effect is worth exploring in future work. 

\subsection{Future evolution of the OC stream}

\begin{figure}
\centering
\includegraphics[width=\columnwidth]{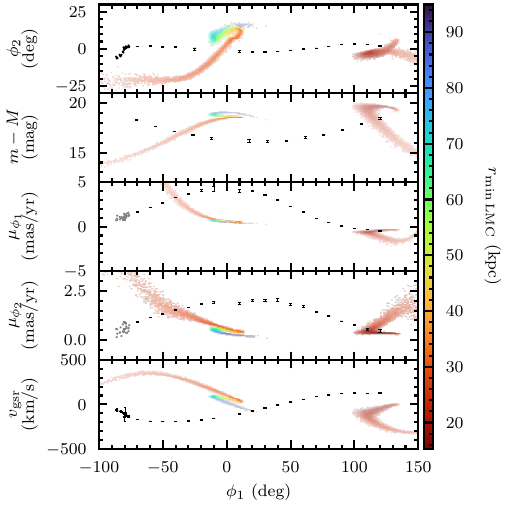}
\caption{Best-fit model of the OC stream integrated 1 Gyr into the future. The panels are identical to those in Figure~\ref{fig:best_fit_Lambda}. The large kicks imparted by the LMC significantly disrupt the stream and create folds and twists in the stream. }\label{fig:oc_future}
\end{figure}

Given the substantial perturbation that the OC stream has experienced, it is interesting to consider what it will look like in the future. For this, we take the best-fit model from Section~\ref{sec:bf_model} and evolve the model forwards for 1 Gyr from the present day. We note that we assume the LMC experiences no dynamical friction during the forward integration to account for its strong tidal disruption and to avoid it reaching apocenter quickly. The future evolution of the OC stream is shown in Figure~\ref{fig:oc_future}. As expected, the stream is strongly perturbed and even folded over in places.

Due to the LMC's recent infall, there has not yet been enough time to see such perturbed streams. However, the Sagittarius dwarf is expected to have fallen in $\sim6$ Gyr ago and could have had a similar effect on other streams in the Milky Way \citep[e.g.][]{Dillamore+2022}. Similarly complex streams are also shown in \cite{Weerasooriya+2026}, which studied how streams evolve during and after a merger. Thus, our perturbed OC model shows a concrete example of how messy and non-trivial streams can be after a strong perturbation.

\section{Conclusions}
\label{sec:conclusions}

In this work, we presented the discovery of a previously predicted kink in the OC stream. We initially detected this feature using RR Lyrae (see Fig.~\ref{fig:oc_obs_rrl}) and then also found it with RGB stars (see Fig.~\ref{fig:oc_obs_delve}) from DELVE. Finally, we did spectroscopic follow-up within the \sfive survey (see Fig.~\ref{fig:oc_obs_s5}). Interestingly, this kink was significantly less sharp than previous predictions had suggested.

In order to interpret this new feature, we fit the entire stream with a flexible model, including a triaxial Milky Way halo and the LMC. We found that the kink feature was created by a close passage with the LMC. In particular, the kink is the result of two particular aspects of the LMC's flyby. First, the LMC passage occurred when the stream was near apocenter, and the trailing part of the stream approaching apocenter was only weakly perturbed by the LMC. Second, after this closest approach, the LMC flies over the leading portion of the stream, staying nearly parallel to it. As a result, a large portion of the stream is pulled upwards with respect to the stream plane, and the kink represents a transition between this strongly perturbed region and the region further along which remains close to its initial plane.

Next, we used the fits to explore how well the kink can constrain the past orbit of the LMC. Unsurprisingly, we found that including the kink in the fit requires a precise flyby of the LMC to reproduce the feature. In particular, it requires a more distant ($\sim 15$ kpc) and more recent passage ($\sim 238$ Myr ago) than the fit without the kink. Furthermore, we found that this close passage gives a better constraint on dynamical friction, requiring it to be $\sim3.1$ times stronger than the standard Chandrasekhar dynamical friction. We emphasize that the OC has been shown to be sensitive to deformations of the Milky Way and the LMC \citep[][]{Lilleengen_etal_2023}, and thus this value should be interpreted with caution. 

Finally, we explored how our fits constrained the gravitational potential of both the Milky Way and the LMC. For the Milky Way, we found that while the mass profile of the Milky Way is consistent with previous streams, the OC stream needs a triaxial dark matter halo which is misaligned with the disk. In particular, the axis ratios of our dark matter halo are flatter than expected from cosmological simulations, with $c/a\sim0.38$ and $b/a\sim0.83$. Furthermore, the short and long axes are strongly misaligned with the disk. Interestingly, we find that the long axis is closely aligned with the long axis needed to explain the GSE debris. However, we also find that the orientation of our halo differs significantly from the halo inferred from the Sagittarius stream (\citetalias{Vasiliev+2021}). This suggests that the streams are not living in the same effective potential for the Milky Way, likely due to the deformation of the Milky Way and LMC in the presence of each other.

In summary, the OC stream provides a rich dataset with which we can study the Milky Way-LMC interaction and precisely measure the LMC's past trajectory. As methods are developed to fit streams in the deforming potentials of the Milky Way and the LMC, it will be crucial to revisit these fits and robustly measure these quantities.

\section*{Data availability}

The code to perform the data analysis, run the stream models, and make all the figures in this paper is available on GitHub (\url{https://github.com/derkal/OC_kink}). The data tables, best-fit model, and the 1000 realizations are publicly available on Zenodo (\url{https://zenodo.org/records/25525781}).

\section*{Acknowledgements}

DE thanks Eugene Vasiliev for help with \textsc{agama}, discussions on the potential in \citetalias{Vasiliev+2021}, and discussions on the implications of the inferred potential, and thanks Justin I. Read for helpful discussions on dynamical friction. DE also thanks the Stream Team at the University of Surrey for helpful discussions on the project.

This research made use of
\texttt{jupyter} \citep{jupyter},
\texttt{Q3C} \citep{q3c},
python packages \texttt{numpy} \citep{numpy},
\texttt{matplotlib} \citep{matplotlib},
\texttt{scipy} \citep{scipy}. This research also made use of \texttt{astropy},\footnote{http://www.astropy.org} a community-developed core Python package for Astronomy \citep{astropy_1,astropy_2,astropy_3}.

This work made use of the Research Computing and HPC service at the University of Surrey (Eureka2 cluster). It also made use of the DiRAC Data Intensive service (DIaL3) at the University of Leicester, managed by the University of Leicester Research Computing Service on behalf of the STFC DiRAC HPC Facility (\url{www.dirac.ac.uk}). The DiRAC service at Leicester was funded by BEIS, UKRI and STFC capital funding and STFC operations grants. DiRAC is part of the UKRI Digital Research Infrastructure.

DE acknowledges support from the Science \& Technology Facilities Council (STFC) (grant UKRI5120). SK acknowledges support from Science \& Technology Facilities Council (STFC) (grant ST/Y001001/1). TSL acknowledge financial support from Natural Sciences and Engineering Research Council of Canada (NSERC) through grant RGPIN-2022-04794. ON is supported by funding from the European Union Horizon Europe research and innovation programme under the Marie Sk\l{}odowska--Curie grant agreement no.~101209580 (CWEBDWARFS).  DE, SK, TSL, AMG, GFL, SLM, YY, and DBZ  acknowledge support from the Australian Research Council
through Discovery grant DP220102254.

This paper made use of the Whole Sky Database (wsdb) created by Sergey Koposov and maintained at the Institute of Astronomy, Cambridge by Sergey Koposov with financial support from the Science \& Technology Facilities Council (STFC) and the European Research Council (ERC).

DE acknowledges AI use (Claude Code) for minor code and plotting adjustments, code audit, and preparation of the code to make the figures fully reproducible. SK acknowledges AI use (Claude Code, OpenAI Codex, Google Antigravity) for minor code/plotting adjustments, code audit, grammar checks and preparation of the code to make Figures 1-3 fully reproducible.

\bibliographystyle{aasjournal}
\bibliography{citations_lmc}

\begin{appendix}

\section{Numerical convergence of $l_{\rm max}$}
\label{app:lmax}

\begin{figure}
\centering
\includegraphics[width=\columnwidth]{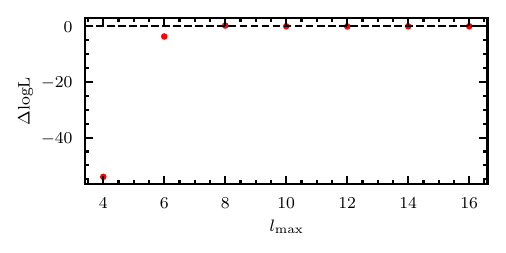}
\caption{$l_{\rm max}$ for the dark matter halo versus the log-likelihood for our best-fit model. This suggests that an $l_{\rm max}$ of at least 8-10 is needed to be numerically converged. For our production runs, we use $l_{\rm max}=12$ to be conservative. }\label{fig:lmax}
\end{figure}

In this work, we find that extremely flattened haloes are needed to explain the OC stream (e.g., see bottom panels of Fig.~\ref{fig:mw_halo_orientation}). These twisted haloes are implemented in \textsc{agama} and described with a multipole expansion up to an $l_{\rm max}$. In order to ensure that we adequately resolve these potentials, in Figure~\ref{fig:lmax} we show how the best-fit model changes as a function $l_{\rm max}$. We see that the log-likelihood plateaus above $l_{\rm max}\sim8-10$. As a result, we conservatively choose $l_{\rm max}=12$ for our fiducial runs.

\section{Posterior parameters}
\label{app:posteriors}

The posterior parameters for the two fits done in this work are shown in Table.~\ref{tab:posteriors}. We also include the posterior parameters from the fits in \citetalias{Vasiliev+2021} for their Milky Way parameters.

\begin{table*}
\centering
\caption{Posterior medians with 16th--84th percentile uncertainties for the fits to the Orphan--Chenab stream with and without the kink stars, and for the fit to the Sagittarius stream of Vasiliev et al. (2021) where the parameter exists.}
\label{tab:posteriors}
\renewcommand{\arraystretch}{1.3}
\begin{tabular}{lccc}
\hline
Parameter & OC (K23 data + kink) & OC (K23 data) & Sgr (Vasiliev et al. 2021) \\
\hline
Milky Way & & & \\
\hline
$v_{c,30}$ (km\,s$^{-1}$) & $180.0^{+3.4}_{-3.5}$ & $178.6 \pm 3.9$ & -- \\
$r_{s,h}$ (kpc) & $37.5^{+8.9}_{-15.3}$ & $34^{+12}_{-15}$ & $7.8^{+2.1}_{-1.6}$ \\
$\gamma$ & $1.37^{+0.16}_{-0.24}$ & $1.47^{+0.22}_{-0.25}$ & $1.20^{+0.20}_{-0.24}$ \\
$\beta$ & $2.13^{+0.22}_{-0.10}$ & $2.18^{+0.29}_{-0.13}$ & $2.44^{+0.19}_{-0.14}$ \\
$\alpha$ & $0.70^{+0.81}_{-0.23}$ & $0.97^{+0.92}_{-0.43}$ & $2.48^{+0.38}_{-0.81}$ \\
$q_{\rm in}$ & $1.46^{+0.40}_{-0.57}$ & $1.27 \pm 0.50$ & $0.614^{+0.071}_{-0.065}$ \\
$q_{\rm out}$ & $0.458^{+0.058}_{-0.049}$ & $0.483^{+0.066}_{-0.070}$ & $0.608^{+0.064}_{-0.055}$ \\
$p_{\rm out}$ & $1.20 \pm 0.11$ & $1.123^{+0.143}_{-0.091}$ & $1.069^{+0.097}_{-0.046}$ \\
$r_q$ (kpc) & $<7.4$ & $<11$ & $57.6^{+8.3}_{-9.5}$ \\
$(c/a)_{\rm out}$ & $0.378^{+0.053}_{-0.033}$ & $0.426^{+0.051}_{-0.062}$ & $0.555^{+0.045}_{-0.036}$ \\
$(b/a)_{\rm out}$ & $0.832^{+0.085}_{-0.067}$ & $0.891^{+0.078}_{-0.101}$ & $0.936^{+0.042}_{-0.078}$ \\
$l_{\rm short}$ (deg) & $10.1^{+4.5}_{-6.8}$ & $16.3^{+4.8}_{-6.5}$ & $318^{+12}_{-16}$ \\
$b_{\rm short}$ (deg) & $44.95^{+0.72}_{-0.86}$ & $43.8^{+1.6}_{-2.4}$ & $-23^{+13}_{-14}$ \\
$l_{\rm long}$ (deg) & $220.6^{+8.4}_{-9.1}$ & $218^{+27}_{-21}$ & -- \\
$b_{\rm long}$ (deg) & $40.6^{+2.4}_{-3.7}$ & $42.9^{+3.0}_{-11.4}$ & -- \\
$M_{\rm MW}(15\,{\rm kpc})$ ($10^{10}\,{\rm M}_\odot$) & $14.2^{+0.8}_{-0.7}$ & $14.7 \pm 0.9$ & $15.9^{+0.3}_{-0.2}$ \\
$M_{\rm MW}(30\,{\rm kpc})$ ($10^{10}\,{\rm M}_\odot$) & $27.3^{+1.1}_{-0.8}$ & $27.4^{+1.1}_{-0.9}$ & $26.5^{+0.4}_{-0.3}$ \\
$M_{\rm MW}(50\,{\rm kpc})$ ($10^{10}\,{\rm M}_\odot$) & $47.2^{+1.3}_{-1.2}$ & $46.0^{+1.8}_{-3.4}$ & $37.6^{+0.7}_{-0.9}$ \\
\hline
LMC & & & \\
\hline
$M_{\rm LMC}(20\,{\rm kpc})$ ($10^{10}\,{\rm M}_\odot$) & $6.90^{+0.69}_{-0.71}$ & $6.09^{+0.93}_{-0.76}$ & -- \\
$M_{\rm LMC,\,tot}$ ($10^{10}\,{\rm M}_\odot$) & $16.4 \pm 2.8$ & $9.4^{+3.5}_{-1.6}$ & $13.5 \pm 3.0$ \\
$r_{s,{\rm LMC}}$ (kpc) & $4.1^{+1.8}_{-1.5}$ & $3.4^{+2.6}_{-1.6}$ & -- \\
$r_{\rm trunc,\,LMC}$ (kpc) & $133^{+47}_{-52}$ & $46^{+78}_{-16}$ & -- \\
$\mu^*_{\alpha,{\rm LMC}}$ (mas\,yr$^{-1}$) & $1.914 \pm 0.020$ & $1.917^{+0.020}_{-0.021}$ & -- \\
$\mu_{\delta,{\rm LMC}}$ (mas\,yr$^{-1}$) & $0.256^{+0.035}_{-0.033}$ & $0.270^{+0.037}_{-0.039}$ & -- \\
$v_{r,{\rm LMC}}$ (km\,s$^{-1}$) & $262.9^{+3.1}_{-3.2}$ & $262.5^{+3.2}_{-3.4}$ & -- \\
$d_{\rm LMC}$ (kpc) & $49.34^{+0.50}_{-0.48}$ & $49.74^{+0.49}_{-0.51}$ & -- \\
$f_{\rm DF}$ & $3.09^{+0.95}_{-0.71}$ & $2.7^{+1.6}_{-1.2}$ & -- \\
\hline
Nuisance parameters & & & \\
\hline
$\sigma_{\phi_2}$ (deg) & $0.090^{+0.079}_{-0.060}$ & $0.108^{+0.081}_{-0.069}$ & -- \\
$\sigma_{\rm DM}$ (mag) & $0.036^{+0.029}_{-0.024}$ & $0.041^{+0.032}_{-0.025}$ & -- \\
$\sigma_{\mu^*_{\phi,1}}$ (mas\,yr$^{-1}$) & $0.061^{+0.022}_{-0.018}$ & $0.048^{+0.021}_{-0.016}$ & -- \\
$\sigma_{\mu_{\phi,2}}$ (mas\,yr$^{-1}$) & $0.026^{+0.017}_{-0.014}$ & $0.024^{+0.016}_{-0.014}$ & -- \\
$\sigma_{v_r}$ (km\,s$^{-1}$) & $4.2^{+1.6}_{-1.2}$ & $4.0^{+2.1}_{-1.2}$ & -- \\
\hline
Background parameter & & & \\
\hline
$f_{\rm bg}$ & $0.268^{+0.084}_{-0.071}$ & -- & -- \\
\hline
\end{tabular}
\tablecomments{The orientation of the short and long axes of the outer halo is given in Galactocentric spherical angles aligned with the disc, with $b=0$ the disc plane and $(l,b)=(0,0)$ the direction from the Sun to the Galactic centre. In the Orphan--Chenab fits from this work, $q_{\rm out}<1<p_{\rm out}$ are the ratios of the short and long axes to the intermediate one. The Sagittarius fit is parameterised by the ratios $q,p>1$ of two axes to the short one; these are converted to the same convention, $q_{\rm out}=1/\min(q,p)$ and $p_{\rm out}=\max(q,p)/\min(q,p)$. $(c/a)_{\rm out}$ and $(b/a)_{\rm out}$ are the short-to-long and intermediate-to-long axis ratios. Upper limits are 95th percentiles, given where the posterior runs into the lower edge of the prior, which occurs for $r_q$ in the OC fits. $M_{\rm LMC,\,tot}$ is the total mass of the truncated LMC profile. The direction of the long axis of the Sgr fit ($(b/a)_{\rm out}=0.94$) is not constrained and is thus not given.}
\end{table*}

\section{Member catalogue}
\label{app:member_catalogue}

In Table~\ref{tab:oc_members} we list the spectroscopic members in the kink as well as their membership probability in the best-fit model. There are 29 stars with $p_{\rm mem}\geq0.9$, and 3 additional stars with $0.8 < p_{\rm mem} < 0.9$. The rest have membership probabilities less than 0.01, showing a clear separation between stream members and background stars.

\begin{table*}
\centering
\caption{Orphan--Chenab kink stars ranked by their membership probability in the best-fit model.}
\label{tab:oc_members}
\begin{tabular}{lrrrrr}
\hline
\textit{Gaia} DR3 source\_id & $\phi_1$ & $\phi_2$ & $v_{\rm gsr}$ & $\sigma_{v}$ & $p_{\rm mem}$ \\
 & (deg) & (deg) & (km\,s$^{-1}$) & (km\,s$^{-1}$) & \\
\hline
6618017730908681088 & $-83.49$ & $-4.52$ & $-73.7$ & 1.8 & 0.99 \\
6619464348908375808 & $-83.88$ & $-3.93$ & $-74.4$ & 1.5 & 0.99 \\
6812889055782133632 & $-85.67$ & $-6.27$ & $-71.4$ & 3.7 & 0.99 \\
6616401826772293248 & $-81.18$ & $-2.06$ & $-92.7$ & 5.5 & 0.99 \\
6616385093580004992 & $-80.89$ & $-2.48$ & $-88.3$ & 1.3 & 0.99 \\
6617692211042079872 & $-82.40$ & $-3.99$ & $-83.0$ & 2.7 & 0.99 \\
6599841433606937600 & $-78.48$ & $1.09$ & $-127.5$ & 0.8 & 0.99 \\
6611869850296545024 & $-78.59$ & $0.55$ & $-112.4$ & 2.2 & 0.99 \\
6599766628160934784 & $-78.08$ & $1.31$ & $-124.6$ & 4.0 & 0.99 \\
6613492042264192000 & $-81.38$ & $-1.81$ & $-98.7$ & 6.4 & 0.99 \\
6599007106144528512 & $-76.33$ & $1.48$ & $-138.5$ & 7.5 & 0.98 \\
6599231956272150656 & $-76.93$ & $1.12$ & $-143.9$ & 1.4 & 0.98 \\
6611993953376745216 & $-79.34$ & $1.03$ & $-111.3$ & 0.8 & 0.98 \\
6611877061546133248 & $-78.84$ & $0.74$ & $-112.6$ & 13.4 & 0.98 \\
6599120699439370112 & $-76.93$ & $1.62$ & $-136.9$ & 9.8 & 0.98 \\
6612270656644731904 & $-79.75$ & $0.39$ & $-125.0$ & 15.0 & 0.98 \\
6812213165368216192 & $-85.71$ & $-5.85$ & $-55.9$ & 7.8 & 0.98 \\
6613132806904880896 & $-80.37$ & $-0.62$ & $-90.9$ & 1.3 & 0.98 \\
6613123186177903744 & $-80.46$ & $-0.24$ & $-116.3$ & 32.5 & 0.97 \\
6598323072473789824 & $-76.90$ & $2.36$ & $-131.7$ & 1.3 & 0.97 \\
6599909324154321152 & $-79.00$ & $1.71$ & $-118.9$ & 2.8 & 0.97 \\
6617992545219977600 & $-83.04$ & $-5.02$ & $-81.0$ & 12.1 & 0.97 \\
6613632878536821760 & $-80.62$ & $1.07$ & $-104.9$ & 1.9 & 0.96 \\
6612272855667982080 & $-79.86$ & $0.44$ & $-144.2$ & 41.9 & 0.96 \\
6813045186432620800 & $-86.09$ & $-6.33$ & $-77.3$ & 3.3 & 0.96 \\
6812636408625902208 & $-86.58$ & $-5.22$ & $-64.6$ & 5.0 & 0.95 \\
6613632019542857088 & $-80.64$ & $0.88$ & $-141.0$ & 7.2 & 0.92 \\
6611953305805705856 & $-79.06$ & $0.64$ & $-98.1$ & 3.9 & 0.92 \\
6612243718610612992 & $-79.81$ & $-0.02$ & $-71.6$ & 33.7 & 0.91 \\
6613628171252681984 & $-80.62$ & $0.99$ & $-123.2$ & 1.6 & 0.88 \\
6812888987062662400 & $-85.66$ & $-6.33$ & $26.3$ & 79.2 & 0.82 \\
6617609124899501312 & $-82.30$ & $-4.21$ & $-103.6$ & 8.7 & 0.81 \\
6816763391161217152 & $-87.37$ & $-7.13$ & $-82.7$ & 2.0 & 0.01 \\
6613315811166298624 & $-80.68$ & $-1.59$ & $-163.9$ & 8.8 & 0.00 \\
6613727127298919936 & $-81.67$ & $2.10$ & $-153.7$ & 3.7 & 0.00 \\
6618410329573474944 & $-82.89$ & $-2.96$ & $54.5$ & 21.2 & 0.00 \\
6615985283664086912 & $-80.21$ & $-2.64$ & $128.5$ & 33.9 & 0.00 \\
6616052014571541632 & $-80.28$ & $-3.07$ & $237.7$ & 27.0 & 0.00 \\
6812361049682337792 & $-86.24$ & $-4.51$ & $-156.0$ & 1.9 & 0.00 \\
6813079099494610048 & $-86.55$ & $-6.09$ & $53.5$ & 1.6 & 0.00 \\
6613146795613144192 & $-80.75$ & $-0.60$ & $206.1$ & 3.6 & 0.00 \\
\hline
\end{tabular}
\end{table*}

\section{Kink location in fits to K23 dataset}
\label{app:kink_spline}

\begin{figure}
\centering
\includegraphics[width=\columnwidth]{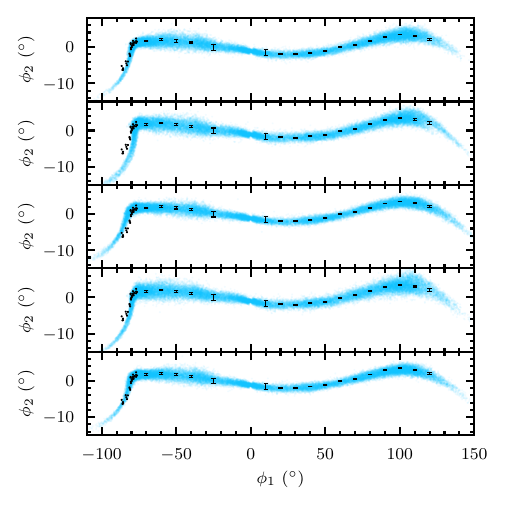}
\caption{Five draws of the OC stream from the fits to the \citetalias{Koposov+2023} dataset. The blue points in each panel show a different realization, the black error bars show the data from \citetalias{Koposov+2023}, and black points show the observed stars in the kink. This shows that the kink feature has additional constraining power since the models do not match the precise location of the kink. }\label{fig:spline_kink}
\end{figure}

The best-fit models in \citetalias{Koposov+2023} suggested that the kink is a sharp feature where the stream is almost folded on itself (see e.g.\ Fig.~\ref{fig:oc_obs_rrl}). In this work, we use a more general form of the Milky Way potential which can reproduce the stream observed in \citetalias{Koposov+2023} with smaller residuals. With these fits, we can test whether the location of the kink feature could have been predicted with the \citetalias{Koposov+2023} dataset. In Figure~\ref{fig:spline_kink} we show five realizations of the stream fit to the \citetalias{Koposov+2023} dataset, which shows that the stream to the right of $\phi_1 \geq -70^\circ$ is consistent with a similar kink to what is observed. Furthermore, it also shows that the kink will have additional constraining power on the model parameters, as shown in Section~\ref{sec:modelling}.

\section{Mock tests with restricted $N$-body model}
\label{app:N-body_model}

\begin{figure*}
\centering
\includegraphics[width=\textwidth]{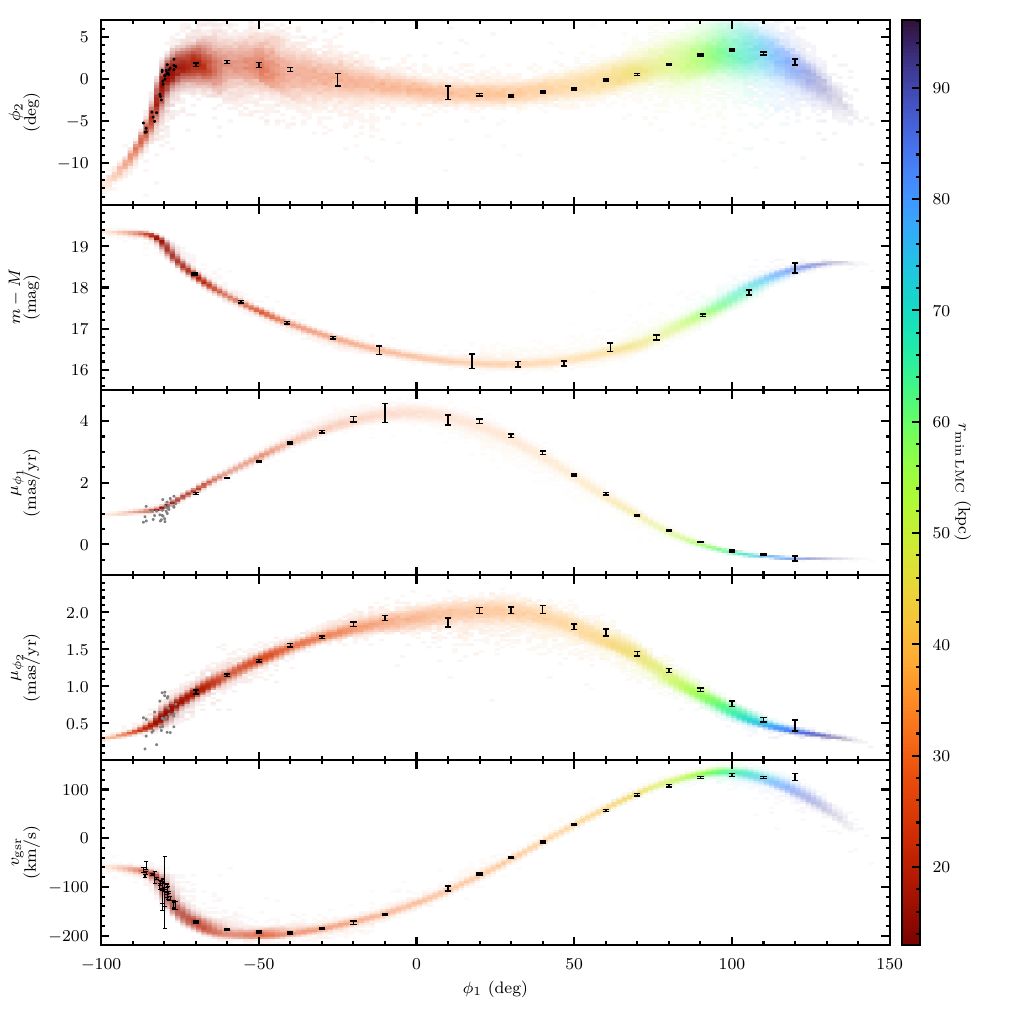}
\caption{Best-fit parameters of the OC stream from the fits in Sec.~\ref{sec:bf_model} evolved with a restricted $N$-body simulation.  The panels are the same as in Fig.~\ref{fig:best_fit_Lambda}. The close match of this model with the data suggests that the particle spray technique is effective at reproducing an $N$-body simulation.}\label{fig:best_fit_RN}
\end{figure*}

\cite{Warren+2025} recently showed that $N$-body models can produce streams that differ significantly from streams produced in particle spray codes, which can affect the LMC mass inferred for the OC stream. To test whether our fits are affected by this, we take our best-fit model identified in Section~\ref{sec:bf_model} and resimulate it as an $N$-body simulation. This is done with the restricted $N$-body technique used in previous works \citep[e.g.][]{Vasiliev+2021,Limberg+2025,Li+2026}, which showed good agreement with $N$-body simulations (\citetalias{Vasiliev+2021}). The technique works by fitting the density of the particles in the progenitor with a low-order multipole expansion ($l_{\rm max}=2$). The particles are evolved in the potential corresponding to this multipole expansion until the following timestep, where the expansion is recomputed. This is implemented in \textsc{agama} \citep{vasiliev_agama}. For this setup, we represent the progenitor with the same initial parameters as the particle spray approach, i.e., a Plummer sphere \citep{Plummer_1911} with a mass of $2\times10^7 \Msun$ and a scale radius of 500 pc, and we simulate the progenitor with $10^5$ particles. The resulting stream is shown in Figure~\ref{fig:best_fit_RN}. This is a close match to the particle spray model shown in Figure~\ref{fig:best_fit_Lambda}, which suggests that the particle spray technique of \cite{Chen+2025a} can adequately reproduce the behavior of an $N$-body simulation in our setup.

In order to estimate how much these differences can bias our result, we do the following exercise. First, we make mock observations of the restricted $N$-body stream. For the spline nodes from \citetalias{Koposov+2023}, we measure the position of the model at each spline node and sample the mock measurement from a Gaussian with the observational uncertainty of that data point. For the kink stars, we take the 32 stars with $p_{\rm mem}>0.8$ and find the closest model particle on the sky to that location and use this as the mock star. We sample its velocity from a Gaussian with its observed uncertainty in radial velocity. We do not change anything for the 9 stars with $p_{\rm mem} < 0.8$ and leave these in as contamination.

Second, we then fit this mock data with our particle spray approach. We use the CMA-ES approach described in Section~\ref{sec:smc_effect} to maximize the likelihood, and we then check how these compare with the true values. We note that since we have added in observational noise to the mock, the best-fit parameters should be offset from the true values. We find that the median offset between the true and recovered parameters is $0.77\sigma$ (where $\sigma$ is the uncertainty on the parameter from our fit in Table~\ref{tab:posteriors}), comparable to the $0.67\sigma$ expected from observational noise alone. Five parameters shift by more than $2\sigma$, compared to the 1.4 expected from observational noise. Two of these are nuisance parameters becoming significantly smaller ($\sigma_{v_r}$ and $\sigma_{\mu_1^*})$ which makes sense since we only scattered the observables by the observational uncertainty. The other three are $x_{\rm NFW}$, the progenitors' $\phi_2$ position, and $q_{\rm in}$ (which is poorly constrained). These changes shift the axis ratio $c/a$ from 0.37 to 0.43 ($1.1\sigma$ change), and the short axis by $4.7^\circ$ ($<1\sigma$ change). Thus, we do not expect that the particle spray approximation will significantly bias the results at a level larger than the statistical uncertainty of our inference.

\section{Acceleration field in OC plane}
\label{app:accel}

\begin{figure*}
\centering
\includegraphics[width=\textwidth]{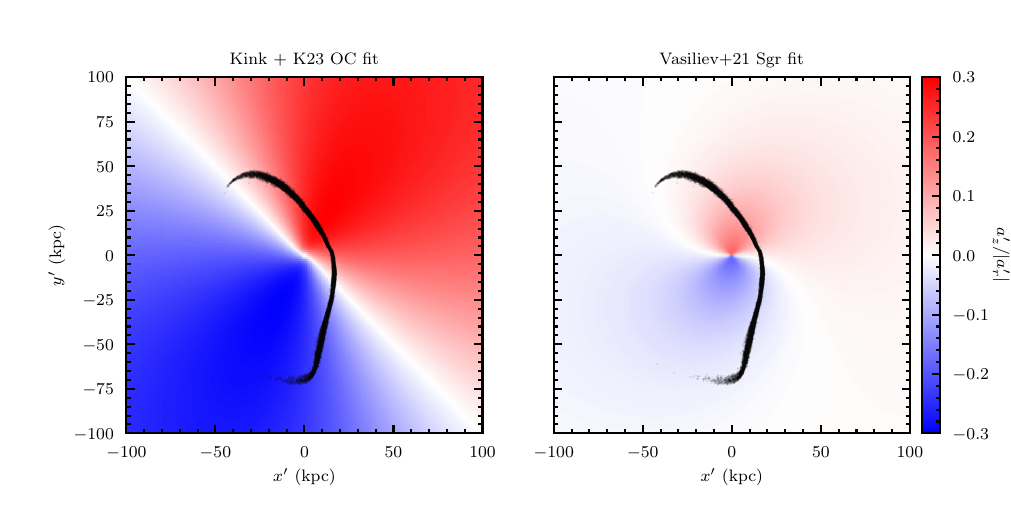}
\caption{Out-of-plane acceleration for the fits in this work compared to those from \citetalias{Vasiliev+2021}. In each panel, we show the mean out-of-plane acceleration compared to the radial acceleration from 100 draws of the chains in each fit. The plot on the left shows the ratio for the OC fits in this work to the kink and the \citetalias{Koposov+2023} data set, while the plot on the right shows it for the fits to the Sagittarius stream in \citetalias{Vasiliev+2021}. }\label{fig:oc_sgr_oop}
\end{figure*}

To further highlight the acceleration field we infer for the Milky Way, and how this compares to the result from \citetalias{Vasiliev+2021}, we next explore the acceleration perpendicular to the OC stream plane. For this, we use the coordinates described in Equation~\ref{eq:stream_plane} and compute the out-of-plane acceleration, $a_z^\prime$, and compare this to the magnitude of radial acceleration, $|a_r^\prime|$. This comparison is shown in Figure~\ref{fig:oc_sgr_oop}. As expected from the flattening, we see that the fits in this work require a substantial out-of-plane acceleration in order to reproduce the OC stream. In comparison, the fits to Sagittarius have significantly less out-of-plane acceleration. 

\end{appendix}

\section*{Affiliations}
\noindent{\footnotesize
$^{1}$~School of Mathematics and Physics, University of Surrey, Guildford, GU2 7XH, UK \\
$^{2}$~Institute for Astronomy, University of Edinburgh, Royal Observatory, Blackford Hill, Edinburgh EH9 3HJ, UK \\
$^{3}$~Institute of Astronomy, University of Cambridge, Madingley Road, Cambridge CB3 0HA, UK \\
$^{4}$~Department of Astronomy and Astrophysics, University of Toronto, 50 St.~George Street, Toronto ON, M5S 3H4, Canada \\
$^{5}$~Dunlap Institute for Astronomy \& Astrophysics, University of Toronto, 50 St George Street, Toronto, ON M5S 3H4, Canada \\
$^{6}$~Data Sciences Institute, University of Toronto, 17th Floor, Ontario Power Building, 700 University Ave, Toronto, ON M5G 1Z5, Canada \\
$^{7}$~Leibniz-Institut f{\"u}r Astrophysik Potsdam (AIP), An der Sternwarte 16, D-14482 Potsdam, Germany \\
$^{8}$~Research School of Astronomy and Astrophysics, Australian National University, Canberra, ACT 2611, Australia \\
$^{9}$~Department of Astronomy \& Astrophysics, University of Chicago, 5640 S Ellis Avenue, Chicago, IL 60637, USA \\
$^{10}$~Kavli Institute for Cosmological Physics, University of Chicago, 5640 S Ellis Avenue, Chicago, IL 60637, USA \\
$^{11}$~NSF-Simons AI Institute for the Sky (SkAI), 172 E. Chestnut St., Chicago, IL 60611, USA \\
$^{12}$~Lowell Observatory, 1400 W Mars Hill Rd, Flagstaff, AZ 86001, USA \\
$^{13}$~Sydney Institute for Astronomy, School of Physics, A28, The University of Sydney, NSW 2006, Australia \\
$^{14}$~School of Physics, University of New South Wales, Sydney, NSW 2052, Australia \\
$^{15}$~Observatories of the Carnegie Institution for Science, 813 Santa Barbara St., Pasadena, CA 91101, USA \\
$^{16}$~School of Mathematical and Physical Sciences, Macquarie University, Sydney, NSW 2109, Australia \\
$^{17}$~Macquarie University Research Centre for Astrophysics and Space Technologies, Sydney, NSW 2109, Australia \\
$^{18}$~Department of Astronomy, University of Virginia, 530 McCormick Road, Charlottesville, VA 22904, USA \\
$^{19}$~Department of Astronomy, University of Washington, Seattle, WA 98195, USA \\
$^{20}$~Department of Physics \& Astronomy, Colgate University, Hamilton, NY 13346, USA \\
$^{21}$~Institute of Astronomy and Physics, Inner Mongolia University, Hohhot 010021, People's Republic of China \\
$^{22}$~Department of Physics and Kavli Institute for Astrophysics and Space Research, Massachusetts Institute of Technology, Cambridge, MA 02139, USA
\par}

\end{document}